%% file: pweth.tex
\documentclass[a4paper,USenglish,cleveref, pdfa]{lipics-v2021}
\pdfoutput=1 %uncomment to ensure pdflatex processing (mandatatory e.g. to submit to arXiv)
\hideLIPIcs  %uncomment to remove references to LIPIcs series (logo, DOI, ...), e.g. when preparing a pre-final version to be uploaded to arXiv or another public repository

\title{The Primal Pathwidth ETH}

\author{Michael Lampis}{Universit\'{e} Paris-Dauphine, PSL University, CNRS UMR7243, LAMSADE, Paris, France}{michail.lampis@dauphine.fr}{https://orcid.org/0000-0002-5791-0887}{Supported by ANR project OPAL (ANR-26-CE48-5754).}

\author{Manolis Vasilakis}
{University of Southern Denmark, Odense, Denmark
\and \url{https://manolisvasilakis.github.io/}}
{vasilakis@imada.sdu.dk}
{https://orcid.org/0000-0001-6505-2977}
{Supported by ERC grant PARAMLP (project no.~101220563) funded by the European Union.
Views and opinions expressed are however those of the author(s) only and do not necessarily reflect those of the European Union or the European Research Council Executive Agency.
Neither the European Union nor the granting authority can be held responsible for them.}

\authorrunning{M. Lampis and M. Vasilakis}

\Copyright{Michael Lampis and Manolis Vasilakis}



\category{} %optional, e.g. invited paper

\relatedversion{} %optional, e.g. full version hosted on arXiv, HAL, or other respository/website
\funding{This work was supported in part by a grant of access to OpenAI models through the ChatGPT for Academic Researchers program.}%optional, to capture a funding statement, which applies to all authors. Please enter author specific funding statements as fifth argument of the \author macro.

\nolinenumbers %uncomment to disable line numbering

\EventEditors{John Q. Open and Joan R. Access}
\EventNoEds{2}
\EventLongTitle{42nd Conference on Very Important Topics (CVIT 2016)}
\EventShortTitle{CVIT 2016}
\EventAcronym{CVIT}
\EventYear{2016}
\EventDate{December 24--27, 2016}
\EventLocation{Little Whinging, United Kingdom}
\EventLogo{}
\SeriesVolume{42}
\ArticleNo{23}
\usepackage{longtable}

\usepackage{tikz}
\usetikzlibrary{arrows.meta, positioning, fit}

\newcommand{\tsat}{3-\textsc{SAT}}

\newcommand{\seth}{\textsc{SETH}}

\newcommand{\ppseth}{$\pw$\textsc{-SETH}}
\newcommand{\pweth}{$\pw$\textsc{-ETH}}
\newcommand{\pw}{\textrm{pw}}

\newcommand{\lcw}{\textrm{lcw}}

\newcommand{\eps}{\varepsilon}

\newcommand{\cmclique}{\textsc{CMCC}}

\newcommand{\aldseth}{\textsc{LD-C-SETH}}

\newcommand{\aldeth}{\textsc{LD-C-ETH}}

\begin{document}

\maketitle

\begin{abstract}

The recently claimed falsification of the Exponential Time Hypothesis (ETH) has
been particularly devastating for parameterized complexity.  Taking this lesson
to heart, we posit that it is important to not only verify which lower bounds
can be recovered from surviving hypotheses, but also to focus on a program that
will classify lower bounds into equivalence classes of increasing solidity. In
this vein, we put forward as a building block the \pweth, which is the
hypothesis that \tsat\ cannot be solved in time $2^{o(\pw)} n^{O(1)}$. Our
thesis is that this is the ``correct'' hypothesis for lower bounds involving
dynamic programming over a linear structure.

This intuition closely links the \pweth\ to the class XNLP. More strongly, we
show that the \pweth\ is \emph{equivalent} to the hypothesis that XNLP is not
contained in FPT. We therefore establish that in order to falsify the \pweth\
one would need to collapse W$[$SAT$]$, and with it all the W-hierarchy, to FPT.

By reusing previous reductions from the XNLP literature and previous work on
the strong variant of the \pweth, we show that lower bounds for numerous
fundamental problems in parameterized complexity are in fact \emph{equivalent}
to the \pweth.

\end{abstract}

\newpage

\tableofcontents

\newpage

\section{Introduction}

The Exponential Time Hypothesis (ETH), posited by Impagliazzo and Paturi
\cite{ImpagliazzoP01}, stated that \tsat\ cannot be solved in time less than
exponential in the number of variables. For a very long time the ETH was widely
accepted and a large body of work has been devoted to proving lower bounds
assuming the ETH. The recent announcement of two preprints, by OpenAI
\cite{OpenAI26} and by Anthropic~\cite{hexagon:2610.00577v1}, falsifying the
ETH was therefore a shocking surprise, especially for the field of
parameterized complexity, for which the ETH was a bedrock assumption.  This has
sparked a discussion on how to replace the ETH as a foundation for hardness.

Our goal in this paper is two-fold: First, we would like to contribute to this
discussion by putting forward a natural hypothesis, called the \pweth, which
allows us to recover numerous ETH-based lower bounds verbatim, while still
being more credible than several alternatives. Therefore, a reader looking to
swap the ETH as the basis of a reduction with a still surviving hypothesis may
be interested in taking a look at the \pweth, as we give numerous arguments for
why this hypothesis should perhaps be believed, while still maintaining a form
close enough to the ETH that lower bounds for many types of problems may
survive intact. The \pweth\ is the hypothesis that \tsat\ cannot be solved in
time $2^{o(\pw)}n^{O(1)}$, where $\pw$ is the width of a given path
decomposition of the input formula.

Our second, and perhaps more important, goal, is to make the case that the
\pweth\ is not just a more plausible version of the ETH, but is in fact the
basis of a class that captures the complexity of problems solvable via ``simple
dynamic programming''. To this end, we reuse results on the strong version of
the \pweth\ recently investigated in~\cite{Lampis25}; but also observe a very
close relationship with the class XNLP. This allows us to extract from the
related literature several lower bounds for problems solved over a linear
structure. We therefore produce, for the most part without presenting any
genuinely new reductions, a collection of tight bounds which were known under
the ETH, but are now shown to be \emph{equivalent} to the \pweth.

The importance of the second point above should not be underestimated.  The
falsification of the ETH was particularly impactful, because our community had
used it with a mentality focused on lower bounds, while paying less attention
to the need for reductions in the converse direction.  Because the ETH was
universally accepted, when a lower bound was established under the ETH a
problem was typically considered ``settled'' and little further effort was
devoted to the search for other evidence of hardness.  We argue that
\textbf{this was a mistake, and this mistake should not be repeated}. Our
thesis is that the correct response to recent developments is not to look for a
single hypothesis that can be put in the place of the ETH and then proceed with
business as usual.  Instead, we argue for a research program that will
investigate different hypotheses and classify lower bound results into
equivalence classes.  This program would allow us to gain insight on the
relative difficulty of overcoming different algorithmic barriers, and would
have the added benefit that if any further hypotheses are refuted, we would
immediately obtain new algorithms.

The thesis of the paper is therefore that the \pweth\ is an interesting
building block towards a complexity theory of different hypotheses and their
related classes. Our results on the \pweth\ can then be broken down into two
parts.

\subparagraph*{Foundations:} In \cref{sec:prelim} we revisit a number of
natural complexity hypotheses which were known to be implied by the ETH and
observe that these form a nice hierarchy.  Then, in \cref{sec:foundations} we
present the basic arguments about the solidity of the \pweth\ as a hypothesis
and its relation to other hypotheses.  Most importantly, we show that the
\pweth\ is equivalent to the class XNLP, in the sense that disproving the
\pweth\ is both necessary and sufficient to show the existence of FPT
algorithms for all problems in XNLP.  From this we observe that disproving the
\pweth\ would imply that the class W$[$SAT$]$ is contained in FPT and therefore
all of the W-hierarchy collapses to FPT.  We also show that the \pweth\ can be
interpreted as a hypothesis concerning space-bounded non-deterministic Turing
machines (this is natural, given the connection to XNLP).

\subparagraph*{Applications:} In \cref{sec:applications} we present numerous
complexity bounds which are equivalent to the \pweth. We stress here that our
aim is to make the technical content of this section as light as possible and
we make an effort to \emph{not} present any new reductions, with a couple of
limited exceptions. Instead, our results are obtained by reinterpreting either
results known for the strong version of the hypothesis~\cite{Lampis25}; or
results from the XNLP literature, where we just have to verify that the
reduction fulfills some basic properties.  Despite not performing essentially
any new reductions, we are able to observe that many natural questions are
equivalent to the \pweth, notably including tight lower bounds on
\textsc{Coloring} parameterized by pathwidth and \textsc{Max Cut} parameterized
by linear clique-width.

\subsection{Overview of other approaches}

The question of how to deal with the falsification of the ETH is quite pressing
and already several works have tried to address it by replacing the ETH with
another hypothesis: the MIT hardness group \cite{mithardnessgroup2026} has put
forward the ``Satisfiability Hypothesis'' (SH), which goes back
to~\cite{StearnsH90}, and postulates that \tsat\ cannot be solved in time
$2^{O(n^{1-\eps})}$, for any $\eps>0$; Szeider~\cite{szeider2026} has advocated
for the adoption of the $k\!\times\!k$-\textsc{Clique} hypothesis, which states
that $k$-\textsc{Clique} cannot be solved in time $k^{o(k)}$ on graphs with
$k^2$ vertices; while Molter ~\cite{molter2026} has observed that many lower
bounds can be obtained from the hypothesis that W$[1]\not\subseteq\ $FPT.

Our point of view is that, even though this type of investigation is valuable
in tracing the current algorithmic frontier, it risks repeating the same
fundamental mistake that was made with the ETH, because it eludes the question
of which of the lower bounds implied by one's chosen hypothesis are in fact
significantly more credible than the hypothesis itself. To give a concrete
example, \textsc{Coloring} parameterized by pathwidth was shown by Lokshtanov,
Marx, and Saurabh~\cite{LokshtanovMS18b} not to admit a $\pw^{o(\pw)}n^{O(1)}$
time algorithm, under the ETH. This lower bound cannot be recovered under the
SH~\cite{mithardnessgroup2026}  (which is not granular enough); but can be
recovered verbatim from both $k\!\times\!k$-\textsc{Clique} and
W$[1]\not\subseteq\ $FPT~\cite{molter2026,szeider2026}. One of the messages of
our work, however, is that breaking the lower bound for \textsc{Coloring}
appears to be \emph{significantly} harder than breaking either of these
hypotheses; indeed breaking this lower bound is \emph{exactly as hard} as
disproving the \pweth.

Conversely to the above, a remarkable recent work of Koana and
Kumabe~\cite{koana2026} has initiated an investigation that perfectly aligns
with the spirit of what we propose, as they show that tight lower bounds for
several important problems (e.g.~\textsc{Steiner Tree} parameterized by the
number of terminals, \textsc{Set Cover} parameterized by the size of the
universe) are in fact \emph{equivalent} to W$[1]\not\subseteq\ $FPT. By
identifying a condition that is both necessary and sufficient for their lower
bounds to hold, Koana and Kumabe therefore give a precise characterization of
the complexity of the problems in question. Our goal in this paper is to
perform a similar investigation, but focusing on problems which appear to be
harder, as shown by the fact that falsifying the \pweth\ would not only imply
that FPT=W$[1]$, but would collapse all of the W hierarchy to FPT.

\subsection{Our approach}

Our approach is an outgrowth of two lines of work: on the class XNLP and its
variants
\cite{BodlaenderCW22,BodlaenderGJJL25,BodlaenderGNS24,BodlaenderGS26,ElberfeldST15};
and on the strong version of the \pweth, called the \ppseth, which states that
\tsat\ cannot be solved in time
$(2-\eps)^{\pw}n^{O(1)}$~\cite{Lampis25,Lampis26a,Lampis26b}. Indeed our
investigation can be summarized both as ``\ppseth\ but less fine-grained'' or
as ``XNLP-completeness, but with more careful reductions''.  

Both of these lines of work have so far aged well in the context of new
algorithmic developments. On the one hand, the work on XNLP concerns problems
which are typically XP by pathwidth or a similar parameter, and for which often
previous hardness evidence was based on W[1]-hardness. Even though it still
seems unlikely that W$[1]\subseteq FPT$, it now appears quite valuable to have
more solid hardness evidence for such problems, as offered by the class XNLP.
On the other hand, the work on the \ppseth\ concerned problems for which lower
bounds were based on the (now falsified) \seth; since the \ppseth\ still
survives (and is indeed implied by several other still surviving hypotheses
\cite{Lampis26a}), these bounds remain intact (for the moment). More
importantly, in both cases we are dealing with a ``completeness'' program,
where instead of just lower bounds one typically establishes equivalences.
Hence, even in a hypothetical future where the \ppseth\ would be falsified or
XNLP$\subseteq$FPT, these results would turn from lower bounds into
algorithms.\footnote{Note that in the case of the \seth\ this argument is not
hypothetical. For example, \cite{Lampis26a} established an equivalence between
the \seth\ and $q$-\textsc{Coloring} parameterized by a modulator to constant
tree-depth, which in fact preserves running time gains exactly. Together with
the falsification of the ETH, this equivalence yields a sub-exponential
algorithm for the latter problem. This result was more recently rediscovered
using different methods by \cite{kundu2026}.}

Given the above, we argue that the \pweth\ fills a natural need: we need a tool
that allows us to reason about problems solvable via simple dynamic
programming; is less fine-grained (hence more credible and easier to handle)
than the \ppseth; while providing some quantitative bound on the running time
(whereas XNLP-completeness is typically used to rule out fixed-parameter
tractability only).

There are now two questions to answer: (i) where is the \pweth\ located in
relation to other natural hypotheses? (ii) which lower bounds are equivalent to
the \pweth? We give more details about both of these below.

\subsection{Relations with other complexity hypotheses and classes}

Since our goal is to set up the \pweth\ as a building block for fine-grained
reductions, our first step is to locate its position in relation with other
reasonable complexity hypotheses. To this end we consider, in addition to
Szeider's $k\!\times\!k$-\textsc{Clique} hypothesis, the hypothesis that
$k$-\textsc{Clique} admits no $f(k)n^{o(k)}$ algorithms; the hypothesis that
(unbounded arity) \textsc{CNF-SAT} cannot be solved in time $2^{o(n)}m^{O(1)}$;
the standard hypotheses that FPT is different from W$[1]$ and W$[2]$; and the
hypothesis that the satisfiability of bounded fan-in boolean circuits of $n$
inputs and depth $d$ cannot be solved in time $2^{o(n)+O(d)}$.  The latter
hypothesis, which we call \aldeth, has a rather unusual formulation, which
informally states that the algorithm cannot be sub-exponential in $n$
\emph{even if} we are allowed to be exponential in $d$.  This formulation makes
several relations cleaner and should informally be thought of as a statement on
circuits of depth $d=o(n)$; it is also (as we point out) equivalent to the
hypothesis W$[$SAT$]\not\subseteq\ $FPT and hence can also be equivalently seen
as a hypothesis on the hardness of satisfiability for (general) boolean
formulas.  We show that all the other hypotheses imply the \aldeth, which in
turn implies the \pweth.  This can perhaps be interpreted as solid
circumstantial evidence that the \pweth\ is valid, or at least that it is still
several steps away from the algorithmic frontier.

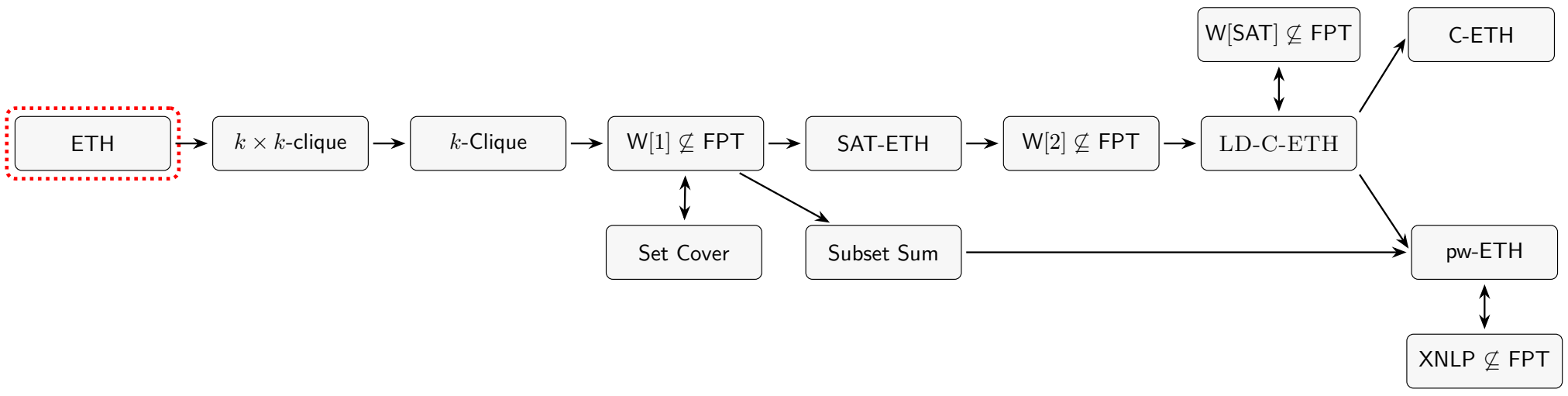
\begin{figure}
\centering

\input{diagram.tex}\caption{Relations between hypotheses discussed in this
paper, defined in \cref{sec:prelim}, see Theorem~\ref{thm:aldeth}.  C-ETH is
the hypothesis that circuit satisfiability cannot be solved in time
$2^{o(n)}s^{O(1)}$, for $n$ inputs and size $s$, and is trivially implied by
\aldeth. Remaining implications are given in Theorem~\ref{thm:barrington2} and
\ref{thm:subsetsum}. Equivalence between \textsc{Set Cover} in time
$2^{o(n)}m^{O(1)}$ and W$[1]\subseteq\ $FPT is given in \cite{koana2026}.
}\label{fig:hyp}

\end{figure}

In addition to the above, we make a strong connection between the \pweth\ and
the class XNLP, which is the class of problems solvable by a non-deterministic
machine with space $f(k)\log n$ and time $f(k)n^{O(1)}$. It is natural to think
of the \pweth\ as a fine-grained analogue of XNLP. However, we significantly
strengthen this intuition by showing that the \pweth\ is not just an analogue
of XNLP but is in fact equivalent to the hypothesis XNLP$\ \not\subseteq\ $FPT,
that is, falsifying the \pweth\ is equivalent to obtaining FPT algorithms for
all problems in XNLP. The ideas used here are the same ideas used in the past
to show that classes of the M hierarchy collapse to FPT if and only if various
versions of the ETH fail \cite{CaiJ01,ChenCFHJKX05}; and more recently used by
Molter to obtain concrete running time bounds from W$[1]\not\subseteq\
$FPT~\cite{molter2026}.  Building on the connection between the \pweth\ and
XNLP, we also obtain a characterization of the \pweth\ in terms of
non-deterministic Turing machines: falsifying the \pweth\ is possible if and
only if it is possible to decide if an NDTM with space $s$ and time $t$ accepts
its input via a deterministic machine that uses time $2^{o(s)}t^{O(1)}$. In
other words, the \pweth\ states that the textbook argument that enumerates the
$2^{O(s)}$ configurations of the NDTM cannot be improved. Falsifying the
\pweth\ would therefore also imply a faster algorithm for \textsc{Subset Sum}.
The relationships between the hypotheses we discuss are summarized in
Figure~\ref{fig:hyp}.

\subsection{Equivalent problems}

 Our goal is to point out results from the literature that already work out of
the box, avoiding as much as possible new reductions or attempts to repair old
reductions.  Despite this, we find that many problems can be readily seen to be
equivalent to the \pweth.

Our first, easier, source of such problems is the recent work on the \ppseth.
A typical example is the $\pw^{(1-\eps)\pw}$ bound on \textsc{Coloring} given
in \cite{Lampis25}, which is equivalent to the \ppseth. Such bounds are
obtained by reductions from and to \tsat, which modify the value of the
parameter in a careful way.  Since in the setting of this paper the bounds are
less fine-grained (and therefore reductions are easier to perform), all the
previous reductions from this literature work immediately.  Informally, the
bounds we obtain here are essentially the previous bounds, but with $(1-\eps)$
replaced by $o()$ and with the \pweth\ replacing the \ppseth.  Similarly to the
results of~\cite{Lampis25}, this approach is versatile enough to give
equivalences between problems whose bounds have different forms, with bounds
ranging from $2^{o(k)}$, to $k^{o(k)}$, to $2^{o(k^2)}$, to $n^{o(k)}$.

Our second source of equivalent problems is the literature on the class XNLP
\cite{BodlaenderCW22,BodlaenderGJJL25,BodlaenderGNS24,BodlaenderGS26,iwoca/BodlaenderM26,iwpec/BodlaenderMOPL23,ElberfeldST15}.
These works have mostly been interpreted as being an effort into
``qualitative'' complexity classification, giving evidence that numerous
problems are not FPT by showing they are XNLP-complete (though a prominent
exception are ``miniaturized'' XNLP-complete problems, which, as we discuss
below, are closely related to the \pweth).  Nevertheless, reductions in this
area typically originate from a few basic problems, such as a chained version
of $k$-\textsc{Clique} or the acceptance problem for a machine with $k$ integer
counters. We focus on the Chained version of $k$-\textsc{Clique} and give a
more careful definition of the problem. Whereas the standard definition talks
about a layered graph on $N$ vertices, where we need to select $k$ vertices
from each layer, we consider a graph on $r$ layers, with $k$ groups of $n$
vertices in each layer, so of order $N=nkr$.

A key insight of our work is that this distinction is crucial for fine-grained
bounds, because the complexity of the obvious algorithm is of the form
$n^{O(k)}r$, that is, the dependence is different for the width and the length
of the chain.  We show that an algorithm with complexity $n^{o(k)}r^{O(1)}$ is
possible \emph{if and only if} the \pweth\ is false (therefore if and only if
an FPT algorithm is possible).  Armed with this, we then take a look at the
chains of reductions given in these works that start from this basic problem.
The idea is that every reduction that is careful enough, notably by being
linear in $k$, immediately leads to an $n^{o(k)}$-type lower bound for the
target problem. Since usually reducing back to the \pweth\ is easy using the
NDTM characterization, we get \pweth-equivalence for several bounds.

We give a detailed list of all bounds equivalent to the \pweth\ in
\cref{sec:applications}, but a representative list is the following,
where for each problem we give a bound whose violation is equivalent to
falsifying the \pweth:

\begin{enumerate}

\item Single-exponential FPT problems: an algorithm with running time
$2^{o(\pw)}n^{O(1)}$ for any of \textsc{Independent Set} (and its
generalization $d$-\textsc{Scattered Set} for fixed $d$); \textsc{Dominating
Set} (and its generalization $r$-\textsc{Dominating Set} for fixed $r$);
$k$-\textsc{Coloring} for fixed $k$.

\item FPT problems of higher complexity: an algorithm with running time
$\pw^{o(\pw)}n^{O(1)}$ for \textsc{Coloring}; an algorithm with running time
$2^{o(\pw^2)}n^{O(1)}$ for $C_4$-\textsc{Hitting Set}.

\item XNLP-complete problems on graph widths: algorithms with running times
$\Delta^{o(\pw)}n^{O(1)}$ for \textsc{List Coloring}, \textsc{Capacitated
Dominating Set}, or \textsc{Capacitated Vertex Cover}; an algorithm with
running time $\Delta^{o(\lcw)}n^{O(1)}$ for \textsc{Max Cut}, where $\lcw$ is
the linear clique-width and $\Delta$ the maximum degree.

\end{enumerate}

We can see that the list contains bounds that match the complexity of the best
algorithm and covers problems of different complexity profiles, with the common
thread being that for all problems the best algorithm is a simple dynamic
programming (assuming the \pweth).

\subsection{Techniques}

The main contribution of this paper is conceptual: we point out that the
\pweth\ is a natural hypothesis that has connections to other complexity
hypotheses and can be readily seen to be equivalent to numerous interesting
complexity bounds. Among the results relating the \pweth\ to other hypotheses,
the equivalence between the \pweth\ and XNLP$\ \not\subseteq\ $FPT has, to the
best of our knowledge, not been explicitly observed before. It is worth noting,
however, that the \pweth\ can be seen as a variant of the study of
``miniaturized'' XNLP-complete problems, where the parameter is pathwidth
divided by $\log n$; since several such problems are XNLP-complete and admit
straightforward reductions to and from \tsat, the equivalence we show can be
obtained along this route, using standard arguments
\cite{BodlaenderGNS24,PilipczukW18}.  To give a clearer self-contained
presentation we prove the equivalence using a Win/Win argument due
to~\cite{CaiJ01,ChenCFHJKX05}.  The remaining results of that section heavily
reuse corresponding connections around the \ppseth\ \cite{Lampis25,Lampis26a}.

Regarding the applications of the \pweth, the translation of bounds from the
\ppseth\ to our less fine-grained setting is immediate. On the other hand, we
believe that our XNLP-based results pinpoint an important distinction among
XNLP-complete problems, which was previously overlooked in the literature.
Traditional W[1]-hard problems such as $k$-\textsc{Clique} involve two
variables ($n$ and $k$) such that the ``search space'' has size $n^k$. However,
as we mentioned, for problems such as \textsc{Chained Clique} the input size
can be seen as defined by two variables $N=r\times n$, where the natural
algorithm has a running time that is XP-type only in one of the two (namely
$n^kr$ for \textsc{Chained Clique}). The fact that a problem is XNLP-complete,
then, should not informally be read as an indication that $k$ has to be in the
exponent of the \emph{whole input size}; instead many problems have a natural
search space size which is potentially much smaller than $N^k$, where $N$ is
the size of the input, and a fine-grained analysis should aim to understand
this and prove optimality for the correct bound. We believe that our
fine-grained investigation of XNLP reductions is a first step towards a better
understanding of what are the relevant parameters for each problem. To give a
concrete example, there are several natural problems (\textsc{Capacitated
Dominating Set, Out-degree Orientation}) for which the natural dynamic
programming algorithm has complexity $\Delta^{O(\pw)}n^{O(1)}$. Such problems
nicely map into the \textsc{Chained Clique} framework, and we can obtain
\pweth\ equivalence for a bound of the form $\Delta^{o(\pw)}n^{O(1)}$. We
believe that this is more nuanced than claiming that the problem cannot be
solved in time $n^{o(\pw)}$, even though one may initially be tempted to treat
the two bounds interchangeably. Furthermore, this highlights a natural
question, which is often overlooked, as a $\Delta^{o(\pw)}n^{O(1)}$ is
\emph{weaker} than an $n^{o(\pw)}$ bound (since $\Delta\le n$): are the two
forms equivalent? We do not believe this to be the case, and the \pweth\ may be
a tool in answering such questions.

\subparagraph{Paper Organization.} We give definitions and justify the
relations between hypotheses of \cref{fig:hyp} in \cref{sec:prelim}; in
\cref{sec:foundations} we show the equivalent characterizations of the \pweth\
and its implication by the \aldeth; in \cref{sec:applications} we give a
collection of lower bounds equivalent to the \pweth; we end with some
directions for future research in \cref{sec:conclusion}.

\subparagraph{Disclosure on the Use of AI.} Used for the generation of
\cref{fig:hyp,fig:flow-bag-step,fig:orientation-cut}, proof checking, and minor
improvements on the writing.

\section{Preliminaries}\label{sec:prelim}

We assume the reader is familiar with the basics of parameterized complexity,
as given for example in~\cite{CyganFKLMPPS15}. A more recent topic, not covered
by~\cite{CyganFKLMPPS15} is the class XNLP, which was given this name in
\cite{BodlaenderGNS24}, but was actually originally defined under another name
by Elberfeld, Stockhusen, and Tantau in~\cite{ElberfeldST15}.  A closely
related class was also studied by Guillemot~\cite{Guillemot11}.

\subsection{Complexity Hypotheses}

The main hypothesis we consider is the following.

\begin{definition} The Pathwidth-ETH (\pweth) posits that there is no algorithm
solving \tsat\ in time $2^{o(\pw)}n^{O(1)}$ for instances on $n$ variables,
even if given a path decomposition of the primal graph of width $\pw$ and size
$n^{O(1)}$.  \end{definition}

Note that in the above we assume that the input formula is non-redundant, so
the total size is polynomial in $n$ and that we are given a reasonable path
decomposition of polynomial size. We assume that the decomposition is given, as
is standard in this area, because we want to focus on the complexity of
deciding \tsat, not on the complexity of constructing the decomposition.  The
\pweth\ is a weaker version of the \ppseth, which was defined under this name
in~\cite{Lampis25}, but whose treewidth version was first studied by Iwata and
Yoshida in~\cite{IwataY15}.

One point worth stressing here is that our formulation states that the exponent
of the running time cannot be $o(\pw)$, that is, refuting the \pweth\ would
require an algorithm with running time $2^{\frac{\pw}{f(\pw)}}n^{O(1)}$ for
some (possibly slow-growing) \emph{unbounded} function
$f:\mathbb{N}\to\mathbb{N}$, that is with $\lim_{n\to\infty}f(n)=\infty$.
Furthermore, we make the convention that the function $f$ in the denominator is
non-decreasing and computable; this convention is standard and is sometimes
denoted using ``effective'' little-oh notation $o_{\textrm{eff}}()$
\cite{ChenFlum09,FlumG04,koana2026,molter2026}. We use similar conventions when
we use, for example, the notation $n^{o(k)}$.

It is also worth noting that our formulation is slightly different from the
formulation used in the original definition of the ETH~\cite{ImpagliazzoP01}
and if we had used a definition in that style we would have posited that the
parameter dependence must be at least $c^{\pw}$ for some constant $c>1$. It is
not entirely clear if the two formulations would be equivalent, but the version
using $o()$ is the one that prevailed in the ETH-based lower bound literature
and also has the advantage of being implied by the other version, so we believe
it is preferable.  Furthermore, it makes some of our arguments cleaner. 

We also consider a number of reasonable complexity hypotheses, consistent with
the current algorithmic frontier, mentioned in \cref{fig:hyp}. These are the
following:

\begin{enumerate}

\item $k\!\times\!k$-\textsc{Clique} hypothesis: There is no algorithm solving
$k$-\textsc{Clique} on $k^2$-vertex graphs in time $k^{o(k)}$.

\item $k$-\textsc{Clique} hypothesis: There is no algorithm solving
$k$-\textsc{Clique} on $n$-vertex graphs in time $f(k)n^{o(k)}$, for any
computable function $f$.

\item W$[1]\not\subseteq\ $FPT.

\item \textsc{SAT-ETH}: There is no algorithm that takes as input a CNF formula
$\phi$ on $n$ variables and decides if $\phi$ is satisfiable in time
$2^{o(n)}|\phi|^{O(1)}$. 

\item W$[2]\not\subseteq\ $FPT.

\item \textsc{Low Depth-Circuit SAT} hypothesis (\aldeth): There is no
algorithm which takes as input a \emph{bounded fan-in} boolean circuit $C$ with
$n$ inputs, size $s$, and depth $d$ and decides if $C$ is satisfiable in time
$2^{o(n)}\cdot 2^{O(d)}\cdot s^{O(1)}$.

\end{enumerate}

Informally, the \aldeth\ states that we cannot do significantly better than
brute force to decide the satisfiability of a circuit, \emph{even if} we allow
ourselves time exponential in the depth of the circuit.  Intuitively, the
\aldeth\ should be seen as a hypothesis on the hardness of circuits of depth
$o(n)$, as whenever $d=\Omega(n)$, the $2^{O(d)}$ factor gives us sufficient
time to run the trivial algorithm. As we point out below, an equivalent
formulation of the \aldeth\ is as the hypothesis that W$[$SAT$]\not\subseteq\
$FPT, which is known to be equivalent to the hypothesis that satisfiability of
general boolean formulas cannot be decided in sub-exponential time
\cite{FlumG04}. Here by general boolean formula we mean any expression that can
be constructed from the basic boolean connectives or equivalently any boolean
circuit where all non-input gates have out-degree $1$.

\begin{theorem}

The \aldeth\ is false if and only if W$[\textrm{SAT}\,]\subseteq\ $FPT.

\end{theorem}

\begin{proof}

We use the fact that W$[$SAT$]=$M$[$SAT$]$ and that FPT=M$[$SAT$]$ if and only
if there is a sub-exponential algorithm for boolean formulas, as shown in
Theorem 4.4 and Corollary 4.3 of \cite{FlumG04}. Here, a boolean formula is
essentially a boolean circuit where every non-input gate has out-degree $1$ and
the question is whether, given a formula of size $s$ with $n$ inputs one can
decide if it is satisfiable in time $2^{o(n)}s^{O(1)}$. We want to show that
this question is equivalent to the \aldeth.

One direction is easy, using a standard trick that turns any circuit into a
formula (see e.g.~\cite{Lampis26a}) at a cost exponential in the depth. In
particular, if we are given a fan-in $2$ circuit of depth $d$ and size $s\le
2^d$, we can transform the DAG into a tree by taking an appropriate number of
copies of every gate that has out-degree larger than $1$. This results in a
formula of size $s'=O(2^d)$.  Running the supposed algorithm on this formula
disproves the \aldeth.

For the converse direction, we rely on a classical theorem of Spira which
states that any boolean formula can be rebalanced to have logarithmic depth
(see Theorem 2 of~\cite{BonetB94}). More precisely, given an arbitrary formula
with $n$ inputs and size $s$, one can in polynomial time construct an
equivalent formula of depth $d=O(\log s)$. Applying an algorithm falsifying the
\aldeth\ to this balanced formula would be fast enough to imply FPT=W$[$SAT$]$.
\end{proof}

We now explain that the relations between the previously mentioned hypotheses are as depicted in \cref{fig:hyp}.

\begin{theorem}\label{thm:aldeth}
For the hypotheses given above we have $1\Rightarrow 2 \Rightarrow 3
\Rightarrow 4\Rightarrow 5 \Rightarrow 6$. 
\end{theorem}

\begin{proof}
The implication $1\Rightarrow 2$ is given in \cite{szeider2026}. Statement $2$
trivially implies $3$, as $k$-\textsc{Clique} is complete for W$[1]$. The
implication $3\Rightarrow 4$ is given in \cite{molter2026}. For $4\Rightarrow
5$ we rely on the fact that M$[2]\subseteq\ $W$[2]$ and if M$[2]\subseteq\
$FPT, then the \textsc{SAT-ETH} is false by \cite[Corollary 4.3 and Theorem
4.4]{FlumG04}.  Finally, W$[2]\subseteq\ $W$[$SAT$]$, which justifies the
remaining implication \cite{ChenFlum09}.  \end{proof}

\subsection{Basic Problem}

In the XNLP literature, hardness is usually obtained via reductions that
originate in two types of problems: (i) ``chained'' variants of standard
problems (\textsc{Clique}, \textsc{Dominating Set}, \textsc{SAT}) or (ii)
acceptance problems for non-deterministic machines (automata) with limited
memory. We give below a slightly more careful definition for a chained variant
of \textsc{Clique}, which we plan to use to show equivalence between the
\pweth\ and XNLP.

\begin{definition}[\cmclique] The $(k,n)$-\textsc{Chained Multicolored Clique}
problem is the following: we are given as input an $N$-vertex graph $G=(V,E)$
with $N=nkr$, and a partition of $V$ into $k\cdot r$ sets $V_{i,j}, i\in[r],
j\in[k]$ such that (i) $|V_{i,j}|=n$ for all $i,j$ and (ii) for all $uv\not\in
E$ with $u\in V_{i_1,j_1}$ and $v\in V_{i_2,j_2}$ we have $|i_1-i_2|\le 1$. The
question is whether there exists a set $S\subseteq V$ which selects one vertex
from each part, that is $|S\cap V_{i,j}|=1$ for all $i,j$, and $G[S]$ is a
clique.  \end{definition}

We remark that we have defined the problem by explicitly naming the number of
colors $k$, the size of each color class $n$, but also the length of the chain
$r$. In the standard definition~\cite[Theorem~11]{BodlaenderGNS24} the
\cmclique\ problem is shown to be XNLP-complete with parameter $k$, without
making a big distinction between $n$ and $r$. However, our motivation is that
the basic algorithm solving this problem has complexity $n^{O(k)}r$, that is,
its dependence on $r$ is much milder.  Our working assumption will be that it
is impossible to solve the problem in $n^{o(k)}r^{O(1)}$ and we will show that
this is equivalent to the \pweth.

\section{Foundations}\label{sec:foundations}

In this section we establish several equivalent characterizations of the
\pweth\ as well as its relations with other reasonable hypotheses, which may be
seen as evidence for its solidity. We first lay some groundwork in
\cref{sec:robust}, where we show that various modifications of the \pweth\
produce an equivalent hypothesis.  Then in \cref{sec:xnlpequiv} we show that a
refutation of the \pweth\ would be possible \emph{if and only if} one could
also obtain FPT algorithms for all problems in XNLP.  This is established in
Theorem~\ref{thm:xnlp}, which has the following interesting interpretation:
there is an FPT algorithm for \cmclique\ if and only if there is an algorithm
for the same problem running in time $n^{o(k)}r^{O(1)}$, or equivalently,
asymptotically improving the exponent of the trivial $n^{O(k)}r$ time algorithm
even by a tiny amount is sufficient to render the problem FPT. This result
seems somewhat counter-intuitive at first, as similar results are not known for
$k$-\textsc{Clique} or $k$-\textsc{Dominating Set} (that is, an $n^{o(k)}$
algorithm for $k$-\textsc{Clique} does not necessarily imply that FPT$=$W[1]).
However, as we explain, there is some precedent for such equivalences and
indeed the basic Win/Win argument used to prove Theorem~\ref{thm:xnlp} has been
known since~\cite{CaiJ01,ChenCFHJKX05}.

In \cref{sec:ndtm} we consider non-deterministic Turing machines of
space $s$ and time $t$ and recall that the standard algorithm to decide if such
a machine accepts would run in time roughly $2^st$, by enumerating all
configurations and solving reachability. We observe that the \pweth\ is
equivalent to the hypothesis that this algorithm cannot be significantly
improved, that is, the \pweth\ is false if and only if we can solve the same
problem in time $2^{o(s)}t^{O(1)}$. This result (Theorem~\ref{thm:ndtm}) is
based on Cook-Levin constructions which have appeared before, in particular in
\cite{IwataY15}.

Finally, in \cref{sec:aldeth} we reuse the idea of~\cite{Lampis26a}
where Barrington's theorem was applied to show that the satisfiability of
circuits of small depth can be reduced to the satisfiability of CNF formulas of
small pathwidth. As a result, we show in Theorem~\ref{thm:barrington2} that
refuting the \pweth\ would require refuting the \aldeth, which would in turn
imply FPT algorithms for all problems in W$[$SAT$]$ by
Theorem~\ref{thm:aldeth}.  In the same section we also note that other evidence
supporting the \ppseth, such as the hardness of \textsc{Subset Sum}, can
readily be converted into evidence for the \pweth.

\subsection{Robustness}\label{sec:robust}

We begin this section by establishing that the \pweth\ is quite robust, in the
sense that making small (or not so small) modifications to the problem
specification does not change the validity of the hypothesis. The bulk of the
work relies on similar results established in~\cite{Lampis25} for the \ppseth, which in
turn rely on standard reductions between basic satisfiability problems and the
observation that the pathwidth is not significantly affected by these
reductions. The only difference here is that we obtain equivalence with
formulas where every variable occurs at most $3$ times, while in the context of
\cite{Lampis25} this equivalence is only known for at least $4$ occurrences.
This is because in our context we are allowed to perform transformations which
increase the pathwidth by a constant factor.

Similarly to the \ppseth\ of~\cite{Lampis25}, numerous variations of the
\pweth\ can be obtained by considering (i) the pathwidth of the primal or the
incidence graph of the formula (ii) allowing CNFs of unbounded arity or not
(iii) allowing variables to appear a bounded number of times or not (iv) asking
for an assignment that maximizes the number of satisfied clauses versus an
assignment that satisfies all clauses (v) asking for any assignment or an
assignment that achieves a certain weight objective (e.g. setting few variables
to True). Rather than considering all combinations of this restriction, we show
that the \pweth\ remains the same whether we pick for all choices the option
that makes the problem harder (statement 1 of Theorem~\ref{thm:robust}) or the
option that makes the problem easier (statement 2 of the same theorem).  It
immediately follows that the \pweth\ is also equivalent for all other
combinations of choices.

\begin{theorem}\label{thm:robust}

The following statements are equivalent:

\begin{enumerate}

\item There exists an algorithm that takes as input a CNF formula $\phi$, a
weight target $w$, a satisfaction target $t$, and a path decomposition of the
\emph{incidence graph} of $\phi$ of width $\pw$, and decides if there exists an
assignment that sets at most $w$ variables to True and satisfies at least $t$
clauses of $\phi$ in time $2^{o(\pw)}|\phi|^{O(1)}$.

\item There exists an algorithm that takes as input a 3-CNF formula $\phi$,
where every variable appears in at most $3$ clauses, and a path decomposition
of the \emph{primal graph} of $\phi$ of width $\pw$, and decides if $\phi$ is
satisfiable in time $2^{o(\pw)}|\phi|^{O(1)}$.

\end{enumerate}

\end{theorem}

\begin{proof}

Clearly, the problem of statement 1 is more general, so $1\Rightarrow 2$. To
see this, suppose we have an instance as in statement 2, and set $w:=n$ and
$t:=m$, so we are looking for a satisfying assignment of any weight.
Furthermore, a path decomposition of the incidence graph can be obtained from a
path decomposition of the primal graph by observing that every clause $c$ is a
clique in the primal graph, therefore a bag exists that contains all its
variables. We insert into the decomposition a copy of this bag, where $c$ has
been added, and therefore increase the width by at most $1$. We then execute
the assumed algorithm of statement 1.

For the direction $2\Rightarrow 1$ we rely on Lemmas 6-8 of~\cite{Lampis25}. In
particular, Lemma 6 of~\cite{Lampis25} gives a polynomial-time algorithm which
takes the same input as that described in statement 1 and outputs a new CNF
formula $\phi_1$ and a path decomposition of the \emph{primal graph} of
$\phi_1$ of width $\pw+O(1)$. The algorithm removes the satisfaction target
from the problem but replaces the weight constraint with a weight interval: we
now have two integers $w_1,w_2$ such that $\phi$ has an assignment of weight at
most $w$ satisfying at least $t$ clauses if and only if $\phi_1$ has a
\emph{satisfying} assignment of weight in $[w_1,w_2]$. Then, Lemma 7 of
\cite{Lampis25} removes the weight constraint by producing a new formula
$\phi_2$ which is satisfiable if and only if $\phi_1$ has a satisfying
assignment with weight in $[w_1,w_2]$. The algorithm also gives a path
decomposition of $\phi_2$ of width $\pw+O(\log |\phi|)$. Then, Lemma 8 uses the
standard reduction from \textsc{SAT} to \tsat\ to produce a formula $\phi_3$
which is satisfiable if and only if $\phi_2$ is, but where every clause has
arity at most $3$. Again, this transformation increases pathwidth by at most an
additive constant.

Finally, to modify $\phi_3$ so that all variables appear at most $3$ times, we
perform the following standard transformation. First, suppose there is an
injective mapping from clauses of $\phi_3$ to bags of the decomposition of
$\phi_3$ so that each clause is mapped to a bag that contains all its
variables.  Given a variable $x$ that appears at least $4$ times, let
$B_{i_1},\ldots,B_{i_2}$ be the bags that contain $x$. We replace $x$ with
$i_2-i_1+1$ new variables $x_{i_1},x_{i_1+1},\ldots,x_{i_2}$ and add the
clauses $(x_i \to x_{i+1})$ for all $i\in[i_1,i_2-1]$ as well as the clause
$(x_{i_2}\to x_{i_1})$. If clause $c$ contains $x$ and is mapped to bag $B_i$,
we replace $x$ in $c$ by the variable $x_i$. We now observe that this
transformation preserves satisfiability, as the new clauses force the new
variables to take a consistent assignment; each variable now appears at most
$3$ times; and a path decomposition can be obtained by replacing $x$ with $x_i$
and $x_{i+1}$ in each bag $B_i$, for $i\in[i_1,i_2-1]$, as well as adding
$x_{i_2}$ to all bags in the interval $B_{i_1},\ldots,B_{i_2}$. Performing this
procedure for all variables will at most increase the pathwidth by a constant
factor.

Overall, the composition of these transformations produces a 3-CNF formula
where every variable appears at most $3$ times and a decomposition of width
$O(\pw+\log|\phi|)$, so applying the algorithm of statement 2 to this formula
gives an algorithm establishing statement 1.  \end{proof}

\subsection{Equivalence to the XNLP vs FPT question}\label{sec:xnlpequiv}

We now move on to show that the \pweth\ is equivalent to the hypothesis that
the class XNLP is not contained in FPT. We do this by considering the standard
XNLP-complete problem \cmclique, defined in~\cite{BodlaenderGNS24} and used
also in~\cite{BodlaenderGJJL25} as a starting point of various reductions.
Essentially, we want to show that this problem admits an FPT algorithm if and
only if the \pweth\ is false.  Before proceeding, recall that as discussed our
definition is on a graph with $N=nkr$ vertices, where $r$ is the length of the
chain, and each block of the chain has $k$ groups of $n$ vertices. We show that
improving the trivial $n^{O(k)}r$ algorithm to $n^{o(k)}r^{O(1)}$ is equivalent
to falsifying the \pweth, but also to obtaining an FPT algorithm for \cmclique.

\begin{theorem}\label{thm:xnlp}

The following statements are equivalent:

\begin{enumerate}

\item The \pweth\ is false, that is, there exists an algorithm solving \tsat\
in time $2^{o(\pw)}n^{O(1)}$.

\item There exists an algorithm that solves \cmclique\ in time $f(k)\cdot
n^{o(k)}r^{O(1)}$, for some computable function $f$.

\item There exists an algorithm that solves \cmclique\ in time $f(k)\cdot
N^{O(1)}$, for some computable function $f$, that is, XNLP$\ \subseteq\ $FPT.

\item There exists an algorithm that solves \cmclique\ in time
$n^{o(k)}r^{O(1)}$.

\end{enumerate}

\end{theorem}

\begin{proof}

We first establish the chain of implications $3\Rightarrow 2\Rightarrow
1\Rightarrow 3$.  The implication $3\Rightarrow 2$ is trivial.

Let us establish $2\Rightarrow 1$, with a strategy similar to the standard
reduction that proved that $k$-\textsc{Clique} cannot be solved in time
$n^{o(k)}$ under the ETH. Fix the function $f$ assumed in statement $2$,
suppose without loss of generality that $f$ is increasing and $f(i)\ge i$ for
all $i$, and say that $k$-\cmclique\ can be solved in time $f(k)\cdot
n^{\frac{k}{g(k)}}r^{O(1)}$, for some slow-growing function
$g:\mathbb{N}\to\mathbb{N}$ with $\lim_{n\to+\infty}g(n)=+\infty$. Let
$h:\mathbb{N}\to\mathbb{N}$ be a sufficiently slow-growing function that
satisfies the following: (i) for all $n$ we have $f(h(n))\le n$; (ii) $h(n)$
can be computed in time $n^{O(1)}$; (iii) $\lim_{n\to\infty}h(n)=+\infty$. Such
a function can be constructed if one is given a machine computing $f$ (which is
assumed computable)\footnote{One way is to define $h(n)$ as the output of the
following algorithm: for each $i\in\{1,2,\ldots\}$ compute $f(i)$ until we
either find the first $i$ with $f(i)>n$ or the computation takes more than $n$
steps.  Output the last index $i$ found for which $f(i)\le n$. This satisfies
properties (i) and (ii) by construction and computes a function that tends to
infinity if $f$ is as assumed.}.

We are given a \tsat\ instance $\phi$ together with a path decomposition of
width $\pw$ of the primal graph of $\phi$. Let $B_1,B_2,\ldots,B_t$ be the bags
of the path decomposition and assume that there is an injective mapping from
clauses of $\phi$ to the bags, such that each clause is mapped to a bag that
contains all its variables. A mapping that satisfies the latter condition
exists, because by standard properties of path decomposition every clique of
the primal graph is contained in some bag; the mapping can be made injective by
repeating bags.

We now partition the variables of each bag $B_i$ equitably into $k:=h(\pw)$
parts, each containing at most $\rho=\lceil\frac{\pw+1}{h(\pw)}\rceil$
variables. The partition is arbitrary except that when a clause $c$ is mapped
to a bag $B_i$ we make sure that all the variables of $c$ are in the same part
of $B_i$.

We construct an instance of \cmclique\ as follows: for each bag $B_i$ and each
group of at most $\rho$ variables we enumerate all assignments to the variables
of the group and discard any assignment that falsifies the (at most one) clause
mapped to $B_i$. For each remaining assignment we construct a vertex. We now
make two vertices adjacent if either (i) the two vertices represent assignments
to the variables of two non-consecutive bags or (ii) the two vertices represent
assignments that agree on all common variables.

We observe that the \cmclique\ instance we have constructed has a solution if
and only if $\phi$ has a satisfying assignment. Indeed, if a satisfying
assignment exists, we can select for each group of $\rho$ variables the vertex
representing this assignment. We know this vertex has not been discarded, as
the assignment satisfies all clauses; and we have constructed a clique, as all
selected vertices correspond to assignments that agree on their common
variables. For the converse direction, if we have a clique selecting a vertex
from each group, we can extract an assignment to the variables of $\phi$ which
satisfies all clauses. To see that the assignment we extracted is consistent,
observe that if we attempt to assign different values to a variable $x$, there
must exist consecutive bags containing $x$ for which the selected vertices
represent assignments that give different values to $x$. But then, these
vertices would not be adjacent, contradiction.

The new graph has the following parameters: there are $k=h(\pw)$ parts in each
block, each with at most $n=2^{\rho} = O(2^{\frac{\pw}{h(\pw)}})$ vertices, and
there are $r=t$ blocks.  We observe that $f(k) = f(h(\pw))\le \pw$, while
$n^{\frac{k}{g(k)}} = 2^{o(\pw)}$ and since $t$ is at most polynomial in the
size of the initial formula, we obtain a sufficiently fast algorithm for \tsat.
Here, we used the fact that $\lim_{x\to\infty} g(h(x)) = +\infty$, which
follows because both $g$ and $h$ are unbounded.

For the direction $1\Rightarrow 3$ we use an argument going back to
\cite{CaiJ01,ChenCFHJKX05}. Suppose that $n$-variable \tsat\ can be solved in
time $2^{\frac{\pw}{f(\pw)}}n^{O(1)}$ for some slow-growing function $f$ with
$\lim_{n\to\infty} f(n) = +\infty$. First, note that by
Theorem~\ref{thm:robust}, we can assume that we in fact have an algorithm
solving \textsc{SAT} with the same running time. We show how to use this to
obtain an FPT algorithm for \cmclique\ via a Win-Win argument.

Suppose we are given an instance of \cmclique\ with $N=knr$ vertices in total,
$k$ blocks per layer and $r$ layers. We reduce this instance to an instance of
\textsc{SAT}. Assume without loss of generality that $n$ is a power of $2$
(adding dummy vertices if necessary). For each part construct $\log n$ boolean
variables whose intended meaning is to encode the index of the vertex the
solution selects in this part.  Then, for each pair of non-adjacent vertices
$u,v$, we construct a clause that is falsified if we have selected vertices
$u,v$, that is, if the assignment given to the variables representing the group
of $u$ is equal to the binary representation of the index of $u$ and similarly
for $v$.  These clauses have arity $2\log n$ and only connect groups of
variables from neighboring blocks.  As a result it is not hard to construct a
path decomposition of the primal graph of the resulting instance of width
$O(k\log n)$. Furthermore, it is not hard to see that the new instance is
satisfiable if and only if a clique exists in the original graph.

Let us now consider the running time obtained if we use this procedure to solve
\cmclique. We have a new instance with $N^{O(1)}$ variables and pathwidth
$\pw=O(k\log N)$. We will execute the supposed satisfiability algorithm, which
will take time $2^{\frac{\pw}{f(\pw)}}N^{O(1)}$. If $f(\pw)\ge k$, then this
running time is at most $N^{O(1)}$; if on the other hand $f(\pw)\le k$, then
$\pw$ can be bounded by a function of $k$, hence the exponential part of the
running time can be bounded by a function of $k$. The running time can
therefore be bounded by $g(k)+N^{O(1)}$, for some appropriate function $g$
depending on $f$, which gives an FPT algorithm for \cmclique.  

Finally, it remains to show that statement 4 is equivalent to the others.
However, $4\Rightarrow 2$ is trivial. On the other hand, the encoding of
\cmclique\ to \textsc{SAT} that we used to establish $1\Rightarrow 3$ also
gives $1\Rightarrow 4$.  \end{proof}

\subsection{Non-deterministic machines with bounded space and
time}\label{sec:ndtm}

The result of this section is that the \pweth\ can be seen as equivalent to (a
version of) the assertion that there is no better algorithm to decide whether a
space-bounded non-deterministic Turing machine accepts a certain input than to
produce the configuration graph of the machine and solve reachability. More
precisely, we will talk about machines that use space $s$ and time $t$, for
which the ``obvious'' algorithm would solve reachability on a graph with
$2^{O(s)}t$ vertices, by enumerating for each time step all configurations of
the machine's memory. In order to avoid some technicalities, we will focus on
machines that have space at least $\log n$ and time at least $n$, that is,
machines which have sufficient time to read the input and sufficient space to
store an index to the current input bit being read.

Before we proceed, let us stress that the proof of Theorem~\ref{thm:ndtm} is
just an application of standard Cook-Levin constructions, which have appeared
several times previously. In fact, the theorem can be seen as a restatement of
Theorem 4 of~\cite{IwataY15}, which states that ``\textsc{SAT} parameterized by
pathwidth is EPNL-complete'', except that in our case we use slightly different
phrasing about the parameters of the Turing machines in question and (more
importantly) we do not focus on preserving the constants. A similar
construction is used in \cite{AllenderCLPT14}.

Furthermore, it is worth noting that the bound $t$ is important for
Theorem~\ref{thm:ndtm} in the same way that the time bound separates the
classes XNL and XNLP~\cite{BodlaenderGNS24,ElberfeldST15}. Of course, one can
in all cases assume that a machine that uses space $s$ will run in time at most
$2^{O(s)}$, but here we are intuitively focusing on machines where $t=2^{o(s)}$
(because, if $t=2^{\Omega(s)}$, the $t^{O(1)}$ factor in the running time of
statement $2$ of Theorem~\ref{thm:ndtm} would allow us enough time to solve the
problem with the trivial algorithm). As such, the \pweth\ should not be seen as
a hypothesis on the time required to predict acceptance of an arbitrary
space-bounded NDTM, but only of an NDTM on which we also know some non-trivial
running time bound.

\begin{theorem}\label{thm:ndtm}

The following statements are equivalent:

\begin{enumerate}

\item The \pweth\ is false.

\item There exists an algorithm that takes as input the description of a
non-deterministic Turing machine $M$, an input of $n$ bits, and two integers
$s\ge \log n$ and $t\ge n$, runs in time $2^{o(s)}(|M|\cdot t)^{O(1)}$, and
decides if $M$ has some accepting computation in $t$ steps using $s$ bits of
work space.

\end{enumerate}

\end{theorem}

\begin{proof}

The direction $2\Rightarrow 1$ is easy to see: given a \tsat\ formula $\phi$
and a path decomposition of its primal graph of width $\pw$, there exists a
non-deterministic algorithm that decides if $\phi$ is satisfiable by traversing
the decomposition and non-deterministically guessing the value of each
variable. The machine can be encoded into a description of size $|M|=O(1)$. The
algorithm only needs to keep track of the assignment to the variables of the
current bag and the index of the current bag, so in total uses $s=O(\pw+\log
|\phi|)$ bits of memory while the time $t$ is polynomial in the size of the
decomposition (which is, without loss of generality, polynomial in $|\phi|$).
If one could decide if the NDTM encoding this algorithm accepts in time
$2^{o(s)}t^{O(1)}$ this would solve \tsat\ in time $2^{o(\pw)}|\phi|^{O(1)}$,
disproving the \pweth.

As mentioned, the other direction of the proof follows a standard Cook-Levin
construction and can be performed in the same way as the proof of Theorem~4 of
\cite{IwataY15}. We therefore only sketch the idea. Given a machine as in
statement 2, we can construct a \textsc{SAT} formula with $s\cdot t$ boolean
variables, where for each time step we have $s$ variables encoding the contents
of the memory of the machine at that step. We also need $O(t\log |M|)$
variables to encode the state of the machine at each step; and $O(t\log n)$
variables, to encode the position of the head reading the input at each step.
We can now add clauses to ensure that the values of these variables are
consistent with the workings of the machine and we can observe that clauses
only involve variables corresponding to consecutive steps. Therefore, the
pathwidth of the constructed instance is $\pw=O(s+\log n+\log |M|)$, while its
size is polynomial in $t$ and $|M|$.  Executing the supposed \textsc{SAT}
algorithm on this instance allows us to decide if the machine accepts for some
choice of non-deterministic bits in time $2^{o(s)}(|M|\cdot t)^{O(1)}$.
\end{proof}

\subsection{Sub-linear depth circuits and formulas}\label{sec:aldeth}

In this section we connect the \pweth\ with a natural hypothesis on the
complexity of \emph{circuit} satisfiability. The basic problem is the
following: we are given a boolean circuit of bounded fan-in gates with size $s$
and $n$ inputs.  Clearly, deciding whether the circuit has a satisfying
assignment can be done in time $O(2^n\cdot s)$ by considering all assignments.
The hypothesis that this problem cannot be solved in time $2^{o(n)}s^{O(1)}$
seems relatively solid, as this circuit satisfiability problem is significantly
more general than \textsc{CNF-SAT}.  However, to the best of our knowledge,
this hypothesis does not have a direct relationship to the \pweth.

We therefore consider the hypothesis above but (intuitively) restricted to
boolean circuits of depth $o(n)$. This is very similar in spirit to the work of
\cite{Lampis26a} where a version of the \seth\ was studied for circuits of
depth $\eps n$ (referred to as the \aldseth\ in~\cite{Lampis26a}). However,
rather than explicitly bounding the depth of the allowed circuits, we believe
it is more elegant and fruitful to posit the hypothesis in the following way:
we assume that it is impossible to decide the satisfiability of bounded fan-in
circuits of $n$ inputs and depth $d$ in time $2^{o(n)+O(d)}$, or in other
words, time exponential in the number of inputs is necessary \emph{even if} we
allow ourselves time exponential in $d$. As explained, we call this formulation
the \aldeth, and falsifying it would imply FPT algorithms for all of W$[$SAT$]$
(Theorem~\ref{thm:aldeth}).

Given the above, we will directly reuse the same argument as~\cite{Lampis26a},
which in turn was based on Barrington's theorem, but we will adapt it to the
setting where our hypothesis is less fine-grained. Recall that Barrington's
theorem states that any bounded fan-in boolean circuit of depth $d$ can be
transformed into a bounded-width branching program of width $5$ and length
$2^{O(d)}$. This was leveraged in~\cite{Lampis26a} by using the fact that the
computation of a bounded-width branching program can be directly encoded into a
CNF formula of constant pathwidth. The combination of these ideas allows us to
transform a circuit of depth $d$ and $n$ inputs into a formula of size
$2^{O(d)}$ and pathwidth $n+O(1)$ (more strongly, a formula whose primal graph
is $n$ vertex deletions away from having pathwidth $O(1)$). Therefore, an
algorithm deciding satisfiability of the resulting formula in time
$2^{o(\pw)}|\phi|^{O(1)}$ would take time $2^{o(n)+O(d)}$, falsifying the
\aldeth.

First, recall the statement of Barrington's classical result.

\begin{theorem}[\cite{Barrington89}]\label{thm:barrington} There is an
algorithm which, given a boolean circuit on $n$ inputs with depth $d$, produces
an equivalent branching program on the same inputs with width $5$ and length
$O(4^d)$ in time $O(4^d)$.  \end{theorem}

We put these ideas together in the following theorem.

\begin{theorem}\label{thm:barrington2} If the \pweth\ is false, then there
exists an algorithm that takes as input a bounded fan-in boolean circuit with
$n$ inputs and depth $d$ and decides if the circuit is satisfiable in time
$2^{o(n)+O(d)}$, therefore the \aldeth\ is false.  \end{theorem}

\begin{proof}

Suppose we are given a boolean circuit with fan-in $2$, $n$ inputs, size $s$,
and depth $d$. Assuming the \pweth\ is false, we want to obtain an algorithm
that decides the satisfiability of the circuit in time $2^{o(n)+O(d)}$. Our
first step is to transform the circuit into a branching program of width $5$
using Theorem~\ref{thm:barrington}. This takes time $2^{O(d)}$ and produces a
program of length $2^{O(d)}$. We now use the same construction as Lemma 10 of
\cite{Lampis26a}, so we sketch the details. We construct a CNF formula that has
$n$ variables representing the circuit inputs and $O(1)$ variables for each
layer of the branching program, which are supposed to encode the state the
program will find itself in at that layer. We then add clauses to ensure that
transitions between layers follow the transitions of the program.  All clauses
involve at most $1$ input variable plus the variables of $2$ consecutive
layers.  Therefore, if we remove from the formula the $n$ variables
representing the circuit inputs, the remaining graph has pathwidth $O(1)$,
which implies that the formula has pathwidth $n+O(1)$. Executing the supposed
satisfiability algorithm on the constructed formula decides satisfiability of
the original circuit in time $2^{o(n)+O(d)}$.  \end{proof}

Finally, we note that straightforward adaptations of the arguments of
\cite{Lampis25} show that falsifying the \pweth\ would have surprising
consequences for \textsc{Subset Sum}. This is natural, if one considers the
basic non-deterministic algorithms for this problem and Theorem~\ref{thm:ndtm}
-- indeed an alternative way to obtain the theorem below is simply to analyze
the natural NDTMs, which uses space $O(\log T + \log n)$.  We note that in
\cref{fig:hyp} we point out that a $T^{o(1)}n^{O(1)}$ algorithm for
\textsc{Subset Sum} would imply that FPT=W$[1]$; this follows from
\cite[Footnote~2 of full version]{Bringmann17}. Hence, this gives a second
route through which falsifying the \pweth\ implies FPT=W$[1]$.

\begin{theorem}\label{thm:subsetsum} If the \pweth\ is false, then there exists
an algorithm solving \textsc{Subset Sum} with $n$ elements and target value $T$
in time $n^{O(1)}T^{o(1)}$.  \end{theorem}

\begin{proof}

To obtain the \textsc{Subset Sum} algorithm from a falsification of the \pweth\
we use a reduction from \textsc{Subset Sum} to \tsat\ given in~\cite{Lampis25}
which transforms an instance with $n$ elements and target $T$ into a formula of
pathwidth $\log T+O(\log n)$. Therefore, an algorithm with dependence
$2^{o(\pw)}$ gives a dependence of the form $T^{o(1)}$ on the target value.
\end{proof}

\input{applications.tex}

\section{Conclusions}\label{sec:conclusion}

We have identified the \pweth\ as a natural equivalence basis for quantitative
running time bounds, using essentially ideas that were already present in the
literature. Let us consider how this investigation could move further forward.

\subparagraph*{Inside XNLP.} One of our main contributions is a fine-grained
distinction between the complexities of different XNLP-complete problems. We
showed how reductions from \textsc{Chained Clique} can be used to obtain tight
\pweth-based bounds.  However, other XNLP-complete problems do not obviously
have a form that seems to immediately lend itself to a tight lower bound. Two
such basic problems are \textsc{Accepting NCCM} and \textsc{Timed
Non-deterministic Cellular Automata} (TNCA)~\cite{BodlaenderGNS24}.  We
therefore ask the following: can a tight running time bound be proved for these
problems under \pweth? A positive answer would have the potential to allow many
other reductions to become fine-grained lower bounds.

\subparagraph*{Optimized reductions.} Even when we start from \textsc{Chained
Clique} not every XNLP reduction in the literature is precise enough to give
tight bounds.  Another question is to identify which reductions can be
optimized to recover tight bounds which were sometimes previously known under
the ETH. A  notable case is the complexity of \textsc{Coloring} parameterized
by linear clique-width, where the ETH was known to exclude an $n^{2^{o(\lcw)}}$
algorithm~\cite{FominGLSZ19}, but the current chain of reductions can only give
a linear lower bound on the exponent as a function of $\lcw$, under \pweth.

More broadly, it is worthwhile to reconsider lower bounds previously known
under the ETH and investigate which can be recovered from more credible
hypotheses, including the \pweth. For a notable example, a $2^{o(k^2)}$ lower
bound for \textsc{Independent Set} parameterized by rankwidth was shown by
Bergougnoux, Korhonen, and Nederlof under the ETH~\cite{BergougnouxKN23}. The
MIT hardness group recovers a weaker form of the bound under Weak-ETH
\cite{mithardnessgroup2026}; while Molter~\cite{molter2026} recovers the
original bound under W$[1]\not\subseteq\ $FPT.  We conjecture that this can be
improved to \pweth-hardness, and indeed that the bound should be equivalent to
the \pweth\ if we parameterize by \emph{linear} rank-width.

\subparagraph*{Treewidth} The \pweth\ is of course not the only interesting
hypothesis that gives rise to a natural class, and another natural direction
would be to make the connection between the treewidth version of the \pweth\
and the class XALP \cite{BodlaenderGJPP22}. Most of the results we present here
are likely to transfer to this setting with little effort. Investigating the
complexity of these hypotheses with the hypothesis that circuit satisfiability
cannot be decided in time $2^{o(n)}s^{O(1)}$ for circuits with $n$ inputs and
size $s$ would be extremely interesting. Note that this mirrors the situation
with traditional complexity classes where, to the best of our knowledge, no
inclusion is known between that class W$[$P$]$ on the one side and the classes
XNLP and XALP on the other.

\subparagraph*{Connectivity Problems} Let us also note another prominent
problem, which is a reformulation of a question that has appeared before in the
XNLP literature.  It is not hard to obtain a $2^{o(\pw)}n^{O(1)}$ lower bound
for \textsc{Feedback Vertex Set} under \pweth\ (by, for instance, using the
standard reduction from \textsc{Vertex Cover} to \textsc{Feedback Vertex Set}).
What is significantly less clear is whether this problem can be reduced
\emph{back} to \tsat, as the algorithm that solves this problem is not ``simple
dynamic programming'', but relies on more sophisticated techniques, such as
Cut\&Count. We conjecture that this problem is in fact reducible to the
\emph{parity} version of the \pweth, that is, the hypothesis that it is not
possible to decide in time $2^{o(\pw)}n^{O(1)}$ if a given \tsat\ formula has
an odd number of satisfying assignments. Is this hypothesis equivalent to the
standard form of the \pweth?  Note that in the XNLP literature,
\textsc{Feedback Vertex Set} is known to be XNLP-hard parameterized by
pathwidth divided by $\log n$, but is not known to belong in
XNLP~\cite{BodlaenderGJJL25}, so this can be seen as a form of the same
question.

\newpage

\bibliography{pweth}

\end{document}

%% file: diagram.tex
% Requires in preamble:
% \usepackage{tikz}
% \usepackage{graphicx}
% \usetikzlibrary{arrows.meta, positioning, fit}

\resizebox{0.95\textwidth}{!}{%
\begin{tikzpicture}[
    >=Stealth,
    node distance=0.75cm and 0.65cm,
    classbox/.style={
        draw,
        rounded corners=3pt,
        minimum width=2.45cm,
        minimum height=0.85cm,
        align=center,
        font=\sffamily\normalsize,
        fill=gray!6
    },
    branchbox/.style={
        classbox,
        minimum width=2.3cm,
        fill=gray!6
    },
    arr/.style={
        ->,
        thick,
        shorten >=2pt,
        shorten <=2pt
    }
]

% Main horizontal hierarchy (left to right)
\node[classbox] (eth) {ETH};
\node[classbox, right=of eth] (kxk) {$k\times k$-clique};
\node[classbox, right=of kxk] (kclique) {$k$-Clique};
\node[classbox, right=of kclique] (fpt) {W$[1]\not\subseteq\ $FPT};
\node[classbox, right=of fpt] (sateth) {SAT-ETH};
\node[classbox, right=of sateth] (kdom) {W$[2]\not\subseteq\ $FPT};
\node[classbox, right=of kdom] (dceth) {\aldeth};

% Red dotted rectangle surrounding ETH
\node[draw=red, dotted, line width=1.6pt, rounded corners=4pt, inner sep=3.5pt, fit=(eth)] {};

\node[classbox, above=0.85cm of dceth] (wsat) {W$[$SAT$]\not\subseteq\ $FPT};

% Branching nodes after D-C-ETH
\node[branchbox, above right=0.85cm and 0.8cm of dceth] (ceth) {C-ETH};
\node[branchbox, below right=0.85cm and 0.85cm of dceth] (pweth) {pw-ETH};

% Additional chain shifted further left, leading into pw-ETH
\node[classbox, below=0.85cm of sateth] (subsetsum) {Subset Sum};
\node[classbox, left=0.68cm of subsetsum] (setcover) {Set Cover};

% XNLP
\node[classbox, below=0.85cm of pweth] (xnlp) {XNLP$\ \not\subseteq\ $FPT};

% Arrows along the main chain
\draw[arr] (eth) -- (kxk);
\draw[arr] (kxk) -- (kclique);
\draw[arr] (kclique) -- (fpt);
\draw[arr] (fpt) -- (sateth);
\draw[arr] (sateth) -- (kdom);
\draw[arr] (kdom) -- (dceth);

% Branching arrows from D-C-ETH
\draw[arr] (dceth.north east) -- (ceth.west);
\draw[arr] (dceth.south east) -- (pweth.west);

% Arrows from Set Cover -> Subset Sum -> pw-ETH
\draw[arr] (fpt) -- (subsetsum);
\draw[arr] (subsetsum) -- (pweth);

\draw[arr,<->] (pweth) -- (xnlp); 

\draw[arr,<->] (setcover) -- (fpt);

\draw[arr,<->] (wsat) -- (dceth);

\end{tikzpicture}%
}

%% file: applications.tex
\section{Applications}\label{sec:applications}

In this section we revisit several parameterized problems from the literature
and, for each of them, argue that improving over their standard DP algorithms
is equivalent to falsifying the \pweth. We begin from equivalences that can be
derived from the \ppseth\ literature in \cref{sec:ppseth}; as mentioned this
transformation is mostly straightforward, as the reductions in this setting are
already more fine-grained than what we need here. Then, in
\cref{sec:all-or-nothing-flow} we explain in detail what are the conditions
that an XNLP-completeness reduction needs to satisfy so that the \pweth-based
lower bound on \cmclique\ can transfer to the target problem. We observe that
an important intermediate problem in numerous reductions in the literature is
\textsc{All-Or-Nothing-Flow}, for which current reductions unfortunately do not
fulfill our conditions. We therefore present an alternative (simple) reduction
from \cmclique\ to this problem. Armed with this, we then inspect a collection
of problems from the XNLP literature in \cref{sec:xnlp-equiv}, focusing on
problems whose hardness originates from \cmclique\ or
\textsc{All-Or-Nothing-Flow} and find numerous examples where the existing
reduction already establishes that a tight running time lower bound is
equivalent to the \pweth.

\subsection{Results following from \ppseth}\label{sec:ppseth}

We first list the problems for which we obtain equivalence to the \pweth\ by
known \ppseth\ equivalences.  In all such cases, there is a reduction both from and
to an appropriate CSP variant, thus we are able to reuse existing machinery;
we provide the relevant references in each case.
We note that for most of the listed hardness reductions, one typically reduces from
$4$-\textsc{CSP} with monotone multi-assignments and a domain of fixed size;
\cite[Corollary~18]{Lampis25} implies that this problem does not admit a $2^{o(\pw)} n^{O(1)}$
algorithm, unless the \pweth\ is false.
Conversely, in multiple cases we reduce the listed problem to a weighted variant of CSP,
which admits a $2^{o(\pw)} n^{O(1)}$ algorithm if and only if the \pweth\ is false~\cite[Theorems~5 and~11]{Lampis25}.

\begin{theorem}\label{thm:pwseth-applications}
For each parameterized problem $\Pi$ in \cref{tab:pwseth-applications},
the \pweth\ is false if and only if $\Pi$ admits an algorithm running in
time $f(k) \cdot N^{O(1)}$, where $N$ is the size of the input.
\end{theorem}

\begin{table}[!ht]
\centering
\small
\setlength{\tabcolsep}{4pt}
\renewcommand{\arraystretch}{1.14}
\caption{Running times in \cref{thm:pwseth-applications}.
  Numbering in~\cite{Lampis25,wg/LampisV25} follows the full versions.}
\label{tab:pwseth-applications}
\begin{tabularx}{\linewidth}{@{}>{\raggedright\arraybackslash}X
  >{\raggedright\arraybackslash}p{.20\linewidth} l l@{}}
\hline
\textbf{Problem} & \textbf{Parameter $k$} & \textbf{Function $f(k)$} & \textbf{Reference} \\ \hline
\textsc{CSP} (fixed arity and domain size)
  & primal pathwidth & $2^{o(k)}$ & \cite[Thms.~5, 11]{Lampis25} \\ \hline
$q$-\textsc{Coloring} (fixed $q\ge3$)
  & pathwidth or linear clique-width & $2^{o(k)}$ & \cite[Lems.~22--24]{Lampis25} \\ \hline
$d$-\textsc{Scattered Set} (fixed $d\ge2$)
  & pathwidth & $2^{o(k)}$ & \cite[Lems.~25--26]{Lampis25} \\ \hline
\textsc{Set Cover}
  & incidence pathwidth & $2^{o(k)}$ & \cite[Lem.~28]{Lampis25} \\ \hline
\textsc{Distance}-$r$ \textsc{Dominating Set} (fixed $r\ge1$)
  & pathwidth & $2^{o(k)}$ & \cite[Lems.~29--30]{Lampis25} \\ \hline
\textsc{Coloring}
  & pathwidth & $k^{o(k)}$ & \cite[Lems.~31--32]{Lampis25} \\ \hline
$C_4$-\textsc{Hitting Set}
  & pathwidth & $2^{o(k^2)}$ & \cite[Thm.~33]{Lampis25} \\ \hline
\textsc{Induced Matching}
  & pathwidth or cutwidth & $2^{o(k)}$ & \cite[Thm.~3]{wg/LampisV25} \\ \hline
\textsc{Pure Nash Equilibrium} in graphical games (fixed strategy bound $\alpha\ge2$)
  & pathwidth (fixed out-degree bound $\Delta\ge3$) or cutwidth & $2^{o(k)}$ & \cite[Thm.~2]{esa/LampisL26} \\ \hline
\textsc{Capacitated Vertex Cover} (fixed capacity bound $C\ge3$ or fixed degree bound $\Delta\ge3$)
  & pathwidth & $2^{o(k)}$ & \cite[Thm.~8]{arxiv/LampisV26} \\ \hline
\textsc{Capacitated Vertex Cover}
  & cutwidth & $2^{o(k)}$ & \cite[Cor.~18]{arxiv/LampisV26} \\ \hline
\end{tabularx}
\end{table}

\subsection{All-or-Nothing Flow}\label{sec:all-or-nothing-flow}

As mentioned, our hardness result for \cmclique\ allows us to obtain
\pweth-based lower bounds for problems whose XNLP-hardness proofs originate
with that problem and fulfill some basic conditions. On a high level,
\cmclique\ is a problem defined with three variables, $n,r,k$, with a natural
running time of $n^{O(k)}r$. We are looking for problems with a similar
structure $N,R,K$ such that the natural algorithm runs in time of the form
$N^KR$. To show this is optimal we need a reduction from \cmclique\ such that
(i) $K=O(k)$, (ii) $N=f(k)n^{O(1)}$, and (iii) $R=f(k)n^{o(k)}r^{O(1)}$.
Intuitively, this ensures that an $f(K)N^{o(K)}R^{O(1)}$ algorithm for the
target problem will produce a sufficiently fast algorithm for \cmclique\ to
falsify the \pweth.

As a warm-up, let us recall that \cmclique\ can also be seen as an instance of
\textsc{Binary CSP}. Here, we are given a collection of $N$ variables that can
take $B$ different values, as well as some binary constraints. Each constraint
involves two variables and lists the allowed assignment pairs. The goal is to
find an assignment satisfying all constraints, and this can be done easily in
time $B^{O(\pw)}N^{O(1)}$, if a path decomposition of the primal graph is
given.  It was shown that this problem is XNLP-complete in
\cite[Thm.~13]{BodlaenderGNS24} via a straightforward reduction from \cmclique\
which preserves the parameters as desired, that is, $\pw=O(k)$, $B=O(n)$, and
$N=O(nrk)$. We conclude the following:

\begin{corollary}\label{cor:binary-csp}
  \textsc{Binary CSP} can be solved in time
  $f(\pw) \cdot B^{o(\pw)}N^{O(1)}$ for instances on $N$ variables, alphabet size $B$, and
  pathwidth $\pw$ for some computable function $f$, if and only if the \pweth\ is false.
\end{corollary}

Note that the corollary above also claims the converse reduction but this can
easily be observed, because a \textsc{Binary CSP} instance can be reduced to
\textsc{SAT} using $\lceil\log B\rceil$ boolean variables per original
variable; the resulting formula has pathwidth $O(\pw\log B)$.

Building on this we can obtain several similar hardness results for problems
for which \textsc{Binary CSP} is the source of known XNLP-completeness. One
notable case is the \textsc{All-Or-Nothing Flow} problem. Here, we are given as
input an edge-weighted directed graph $G$ with two special vertices $s,t$ and
are asked to decide if there is a non-zero flow from $s$ to $t$ (respecting the
usual flow conservation conditions) which has the property that every arc carrying
strictly positive flow uses its capacity fully. Observe that if $\Delta$ is the
maximum weighted degree of every vertex of $G$, then the problem admits a
simple $\Delta^{O(\pw)}n^{O(1)}$ algorithm. Is this algorithm optimal?

XNLP-completeness for this problem was originally shown in
\cite[Thm.~6.1]{BodlaenderCW22} when parameterized by pathwidth, but the
reduction was based on a problem for which we do not have \pweth-based
hardness. In fact, another reduction from \textsc{Binary CSP} to
\textsc{All-Or-Nothing Flow} is also given in~\cite{dam/BodlaenderS26},
which, unfortunately, once again we cannot use directly as it does not respect condition (ii).%
\footnote{In particular,~\cite[Theorem~4]{dam/BodlaenderS26} has a preprocessing step so that
  the variables partition the domain that ends up blowing up the size of the domain.}
We thus give our own reduction and establish the following.
Additionally, using~\cite[Lemma~3]{dam/BodlaenderS26} we can further assume that all arcs have capacity 1 or 2 (details omitted).

\begin{lemma}\label{lem:all-or-nothing}
  There is an algorithm solving \textsc{All-Or-Nothing Flow} in time
  $f(k) \cdot \Delta^{o(\pw)}n^{O(1)}$ on graphs with $n$ vertices, maximum weighted degree
  $\Delta$ and pathwidth $\pw$, for some computable function $f$, if and only if the \pweth\ is false.
  The statement holds even if all arcs have capacity 1 or 2.
\end{lemma}

\begin{proof}
  For the converse direction, we observe that the natural DP algorithm for this problem can be
  implemented with a non-deterministic machine using space $O(\pw\log\Delta+\log n)$ and time polynomial in the
  size of the input~\cite{BodlaenderCW22}.  Therefore, if the \pweth\ is false, this would give an
  algorithm in time $\Delta^{o(\pw)}n^{O(1)}$ for \textsc{All-Or-Nothing Flow}.

  We now show that the stated running time for \textsc{All-Or-Nothing Flow}
  would falsify the \pweth. Take an $N$-variable \textsc{Binary CSP} with
  domain $[B]$, $B \in \mathbb{N}$, and a path decomposition of width $p-1$.
  Pad each bag to size $p$.
  Assign each constraint to a bag containing both its variables and
  replace such a bag assigned $q$ constraints by $q+1$ copies, with one constraint per step between copies.
  Denote the resulting bags by $X_1,\ldots,X_m$, each of size $p$.

  \proofsubparagraph{Construction.}
  We construct a multigraph; subdividing each unit-capacity arc into two unit-capacity arcs we can easily obtain
  a simple graph while increasing pathwidth by a constant.
  Introduce vertices $s,t$ for the source and sink.
  For each variable $x\in X_i$, create vertices $x_i,\bar{x}_i$; intuitively, assigning value $a\in[B]$ to
  $x$ means they carry $a$ and $B-a$ units of flow respectively.

  For each $x\in X_1$, introduce $s_x$ and add the arc $s \xrightarrow{B} s_x$ (meaning an arc of capacity $B$)
  as well as $B$ parallel unit arcs from $s_x$ to each of $x_1,\bar{x}_1$.
  Introduce a vertex $t'$ and, from every $x_m$ and $\bar{x}_m$ in the last bag, add $B$ parallel unit
  arcs to $t'$.
  Finally, add the arc $t' \xrightarrow{pB} t$.

  When we say that we \emph{copy} a variable $x$ from bag $X_i$ to bag $X_{i+1}$, we add the unit arcs $x_i \to x_{i+1}$ and
  $\bar{x}_i\to\bar{x}_{i+1}$, each with multiplicity $B$.
  The two cases are illustrated in \cref{fig:flow-bag-step}.
  \begin{itemize}
  \item First assume there is a constraint on variables $x$ and $y$ between bags $X_i$ and $X_{i+1}$, where $X_i=X_{i+1}$.
    Copy every variable in $X_i\setminus\{x,y\}$ from $X_i$ to $X_{i+1}$. For each pair $(a,b)$ satisfying the constraint, introduce two vertices $u$ and $v$ and
    add the arc $u \xrightarrow{2B} v$. Furthermore, add the arcs
    $x_i \xrightarrow{a} u$, $\bar{x}_i \xrightarrow{B-a} u$, $y_i \xrightarrow{b} u$, $\bar{y}_i \xrightarrow{B-b} u$,
    and the arcs $v \xrightarrow{a} x_{i+1}$, $v \xrightarrow{B-a} \bar{x}_{i+1}$, $v \xrightarrow{b} y_{i+1}$, $v \xrightarrow{B-b} \bar{y}_{i+1}$.
  \item Alternatively, there is no constraint between bags $X_i$ and $X_{i+1}$.
    Copy every variable in $X_i\cap X_{i+1}$ from $X_i$ to $X_{i+1}$.
    Since all bags have size $p$, pair the variables of $X_i \setminus X_{i+1}$ with
    those of $X_{i+1} \setminus X_i$. For each such pair $(x,z) \in (X_i \setminus X_{i+1}) \times (X_{i+1} \setminus X_i)$,
    create a vertex $d$ with $B$
    unit arcs from each of $x_i,\bar{x}_i$ and $B$ to each of
    $z_{i+1},\bar{z}_{i+1}$.
  \end{itemize}

  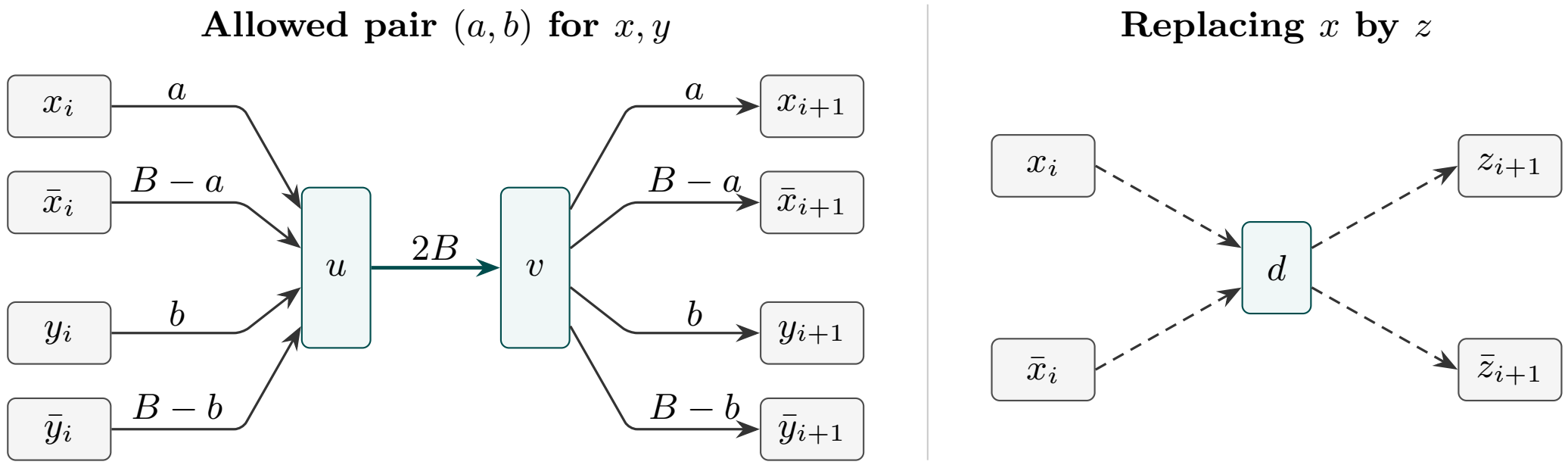
\begin{figure}[htbp]
    \centering

    \begin{tikzpicture}[
      font=\small,
      vertex/.style={draw=black!70, rounded corners=2pt, fill=black!4,
                     minimum height=5.4mm, minimum width=9mm, inner sep=1.5pt},
      middle/.style={vertex, draw=teal!60!black, fill=teal!6, minimum width=6mm},
      arc/.style={-{Stealth[length=2.1mm]}, draw=black!80, line width=.6pt,
                  rounded corners=2pt},
      weight/.style={inner sep=1.5pt, font=\small},
      heading/.style={font=\small\bfseries}
    ]
      \node[heading] at (3.29,2.1) {Allowed pair $(a,b)$ for $x,y$};
      \node[middle,minimum height=1.4cm] (u) at (2.42,0) {$u$};
      \node[middle,minimum height=1.4cm] (v) at (4.16,0) {$v$};
      \draw[arc,draw=teal!60!black,line width=.9pt]
        (u) -- node[weight,above] {$2B$} (v);

      \foreach \var/\row/\capacity/\offset in
        {x/1.41/a/5.1, {\bar{x}}/.57/B-a/1.7, y/-.57/b/-1.7, {\bar{y}}/-1.41/B-b/-5.1}{
        \node[vertex] (left)  at (0,\row) {$\var_i$};
        \node[vertex] (right) at (6.58,\row) {$\var_{i+1}$};
        \draw[arc] (left.east) -- node[weight,above] {$\capacity$} (1.6,\row)
          -- ([yshift=\offset mm]u.west);
        \draw[arc] ([yshift=\offset mm]v.east) -- (4.98,\row)
          -- node[weight,above] {$\capacity$} (right.west);
      }

      \draw[black!20] (7.59,-1.68) -- (7.59,2.3);
      \begin{scope}[xshift=8.6cm]
        \node[heading] at (2.04,2.1) {Replacing $x$ by $z$};
        \node[middle,minimum height=8mm] (d) at (2.04,0) {$d$};
        \foreach \before/\after/\row in
          {x/z/.89, {\bar{x}}/{\bar{z}}/-.89}{
          \node[vertex] (old) at (0,\row) {$\before_i$};
          \node[vertex] (new) at (4.08,\row) {$\after_{i+1}$};
          \draw[arc,densely dashed] (old.east) -- (d);
          \draw[arc,densely dashed] (d) -- (new.west);
        }
      \end{scope}
    \end{tikzpicture}

    \caption{Filling $u\to v$ forces the same splits $(a,B-a)$ and $(b,B-b)$
      in both bags (left). When $z$ replaces $x$, vertex $d$ redistributes
      the $B$ units (right). Solid arrows give capacities and each dashed
      arrow represents $B$ parallel unit arcs.}
    \label{fig:flow-bag-step}
  \end{figure}

  \proofsubparagraph{Correctness.}
  Fix a satisfying assignment $\sigma$. Send $B$ units through each $s_x$, split as
  $(\sigma(x),B-\sigma(x))$. Copies carry both amounts forward. When $z$
  replaces $x$, the vertex $d$ splits those $B$ units according to $\sigma(z)$.
  At a constraint on $x,y$, fill the arcs for $(\sigma(x),\sigma(y))$.
  Their capacities give $x$ and $y$ the prescribed splits in both bags.
  Thus $t'$ receives $pB$ units from the last bag and sends them to $t$.

  Conversely, a positive flow must fill $t'\to t$, so its value is $pB$.
  Every $s$--$t$ path passes through exactly one of the $2p$ vertices
  representing each bag. Since the network is acyclic, the $p$ variable
  pairs in every bag carry $pB$ units in total.

  \begin{claim*}
    For every bag $X_i$ and every $x\in X_i$, the vertices $x_i$ and
    $\bar{x}_i$ together carry $B$ units. A variable common to consecutive
    bags has the same split in both.
  \end{claim*}
  \begin{claimproof}
    The $p$ arcs leaving $s$ each have capacity $B$, so all are full.
    Thus each $s_x$ divides $B$ units between $x_1$ and $\bar{x}_1$.
    Now suppose each pair in $X_i$ carries $B$ units. When $x$ is copied,
    its two vertices send their flow separately to $x_{i+1}$ and
    $\bar{x}_{i+1}$, preserving the split. When $z$ replaces $x$, all $B$
    units pass through $d$ to the two vertices for $z$.

    At a constraint on $x,y$, the other $p-2$ variables are copied and
    account for $(p-2)B$ units. The remaining $2B$ units must pass through
    the arcs for allowed pairs. Each such arc carries either $0$ or $2B$,
    so exactly one arc $u\to v$ is full. The arcs entering $u$ have total
    capacity $2B$, as do those leaving $v$. Conservation forces all of them
    to be full. If the selected pair is $(a,b)$, this gives $x$ the split
    $(a,B-a)$ and $y$ the split $(b,B-b)$ in both bags.
  \end{claimproof}

  For each variable $x$ occurring in a constraint, set $\sigma(x)$ to the
  flow through $x_i$ in any bag containing $x$. These bags form an interval,
  so the claim makes $\sigma(x)$ well defined. At every constraint on $x,y$,
  the pair $(\sigma(x),\sigma(y))$ is the allowed pair whose arc is full.

  \proofsubparagraph{Wrap-up.}
  Each $x_i$ or $\bar{x}_i$ has at most $B^2$ incoming and $B^2$ outgoing
  arcs, each of capacity at most $B$. The vertices $s,t',t$ have weighted
  degree $O(pB)$ and every other vertex has weighted degree
  $O(B)$, giving $\Delta=O(B^3+pB)$. It is straightforward to obtain
  a path decomposition of width $4p+O(1)$ by keeping the $4p$ vertices
  for $X_i$ and $X_{i+1}$ on every step.
  The construction has $(pNB)^{O(1)}$ vertices and arcs in total.
  Consequently, the assumed flow algorithm would solve \textsc{Binary CSP} in $p^{o(p)}B^{o(p)}N^{O(1)}$
  time, thus falsifying the \pweth\ by \cref{cor:binary-csp}.
\end{proof}

\subsection{Equivalences}\label{sec:xnlp-equiv}

We now move on to various other XNLP-hard problems and, using and adapting known results,
obtain the following.

\begin{theorem}\label{thm:applications}
  For each problem $\Pi$ in \cref{tab:applications}, the \pweth\ is false
  if and only if $\Pi$ admits an algorithm running in time
  $f(k) \cdot n^{o(k)}N^{O(1)}$ on inputs of size $N$, for some computable function $f$.
\end{theorem}

\begin{proof}
  If the \pweth\ is false, \cref{thm:ndtm} gives the claimed running time
  from a polynomial-time nondeterministic verifier using $O(k\log n+\log N)$
  bits. We use the cited XNLP membership proofs, with the refinements
  for \textsc{Max Cut} and the reconfiguration problems given below.

  Conversely, start from an instance of \cmclique\
  and follow the reductions in \cref{tab:applications}. Under conditions~(i)--(iii)
  of \cref{sec:all-or-nothing-flow} on the target parameter, base, and size,
  the claimed running time yields a $g(k)n^{o(k)}r^{O(1)}$-time algorithm
  for \cmclique, falsifying the \pweth\ by \cref{thm:xnlp}. Here $g(k)$ also
  absorbs any computable factor in the target base that depends only on $k$.
  Most of the cited reductions meet these conditions directly.

  For \textsc{Scattered Set}, the reduction in~\cite[Thm.~3]{dam/BodlaenderS26}
  starts from a grid CSP of height $h$ with domain $[B]$ and sets $d=B$ and
  a more careful analysis yields that the pathwidth of the constructed graph is $O(h)$ independently of $d$.

  The reduction to \textsc{Circulating Orientation} in~\cite[Lem.~3.4]{BodlaenderCW22}
  adds two vertices whose weighted degrees can grow with the total edge
  weight. We give our own reduction that keeps the maximum weighted degree small.

  \begin{claim*}
    Given a \textsc{Target Outdegree Orientation} instance on a graph $G = (V,E)$
    of pathwidth $p$ and maximum weighted degree $\Delta$, we can construct
    in polynomial time an equivalent \textsc{Circulating Orientation} instance
    on a graph $H$ of pathwidth $O(p)$ and maximum weighted degree $O(\Delta)$.
  \end{claim*}

  \begin{claimproof}
    For each $v\in V$, write $d_v$ for its weighted degree
    and $t_v$ for its prescribed weighted outdegree. We may assume
    $0\le t_v\le d_v$ and that the targets sum to the total edge weight
    of $G$, since each edge contributes to exactly one outdegree.

    To construct $H$, start with $G$ and give each $v\in V$ a \emph{twin}
    $v'$; let $V'$ denote the set of all such twins. For each edge $uv$ of weight $w$ in $G$,
    add its copy $u'v'$ and the two \emph{diagonals} $uv'$ and $vu'$, all
    of weight $w$. For each $v$ with $t_v>0$, add the twin edge $vv'$ of
    weight $2t_v$.

    It is straightforward to see that the pathwidth of $H$ is $O(p)$,
    while both $v$ and $v'$ have weighted degree $2(d_v+t_v)\le4\Delta$,
    thus in a circulating orientation, each must send and receive weight $d_v+t_v$.

    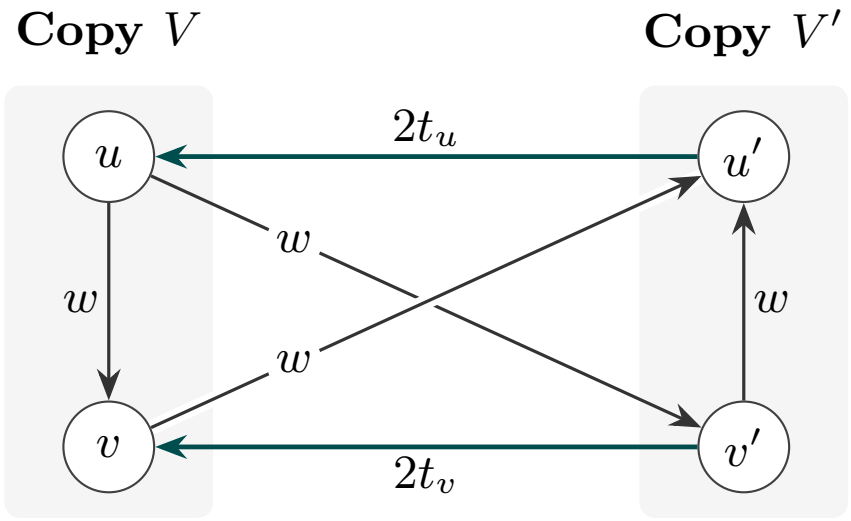
\begin{figure}[htbp]
      \centering

      \begin{tikzpicture}[
        font=\small,
        vertex/.style={circle, draw=black!75, fill=white, minimum size=6mm, inner sep=0pt},
        edge/.style={draw=black!80, line width=.6pt},
        arrow/.style={edge, -{Stealth[length=2.1mm]}, rounded corners=2pt},
        twin/.style={arrow, draw=teal!60!black, line width=.9pt},
        weight/.style={font=\small, inner sep=1.5pt},
        heading/.style={font=\small\bfseries}
      ]
        % The vertical edges belong to the two copies of G.
        \foreach \x/\side in {0/V,4.2/V'} {
          \begin{scope}[xshift=\x cm]
            \fill[black!4, rounded corners=3pt] (-.69,-1.43) rectangle (.69,1.43);
            \node[heading] at (0,1.78) {Copy $\side$};
          \end{scope}
        }
        \node[vertex] (u)  at (0,.96) {$u$};
        \node[vertex] (v)  at (0,-.96) {$v$};
        \node[vertex] (up) at (4.2,.96) {$u'$};
        \node[vertex] (vp) at (4.2,-.96) {$v'$};

        \draw[arrow] (u)  -- node[weight,left]  {$w$} (v);
        \draw[arrow] (vp) -- node[weight,right] {$w$} (up);
        \draw[twin] (up) -- node[weight,above] {$2t_u$} (u);
        \draw[twin] (vp) -- node[weight,below] {$2t_v$} (v);
        \draw[arrow] (u) -- node[weight,fill=white,pos=.26] {$w$} (vp);
        \draw[arrow,preaction={draw=white,line width=2.8pt,-}]
          (v) -- node[weight,fill=white,pos=.26] {$w$} (up);
      \end{tikzpicture}

      \caption{Extending a target orientation. The edge $u\to v$ in $V$ is
        reversed in $V'$.}
      \label{fig:orientation-cut}
    \end{figure}

    Given a target orientation of $G$, use it on $H[V]$ and its reversal on $H[V']$.
    Direct the twin edges into $V$ and the diagonals out of $V$
    (see \cref{fig:orientation-cut}). Then $v$ sends $t_v+d_v$ and $v'$
    sends $(d_v-t_v)+2t_v=d_v+t_v$, as required.

    Conversely, take a circulating orientation of $H$. The four edges replacing
    each $uv$ have equal weight, so swapping $v$ and $v'$ preserves the
    weighted graph. We may therefore assume every twin edge enters $V$.
    Each $v\in V$ sends $d_v+t_v$ in total, of which at most $d_v$ can
    leave $V$ along the diagonals. Its weighted outdegree in $H[V]$ is
    therefore at least $t_v$. Since $H[V]=G$, these outdegrees sum to
    $\sum_{v\in V}t_v$. Hence every vertex meets its target exactly.
  \end{claimproof}

  For \textsc{Max Cut} and both reconfiguration problems, the reductions
  cited in \cref{tab:applications} already give the hardness direction.
  To apply \cref{thm:ndtm} for the converse, it remains to show that the
  corresponding verifiers use $O(k\log n+\log N)$ bits.

  For \textsc{Max Cut}, let $\Delta$ be the maximum degree and $\lcw$ the
  width of the given linear clique-expression.
  As in~\cite[Thm.~2]{BodlaenderGJJL25}, the verifier guesses the side of
  each new vertex and maintains the cut size and two counts per label
  class, one for each side.
  Whenever two nonempty classes are joined, each has size at most $\Delta$,
  since every vertex of one becomes adjacent to all vertices of the other.
  Consequently, we can safely discard the counts of any class whose size
  exceeds $\Delta$, as it will not participate in any further joins and will
  not affect the cut size. In total, we use $O(\lcw\log\Delta+\log N)$ bits.

  For reconfiguration on $G$, let $H=G$ for cliques and $H=\overline{G}$
  for independent sets. Every configuration $S$ is a $k$-clique in $H$.
  To move a token from $x\in S$ to an unoccupied vertex $y$, we check
  that $y$ is adjacent in $H$ to every vertex of $S\setminus\{x\}$.
  For sliding we also check that $xy\in E(G)$.
  We store one vertex $v\in S$ explicitly and the other $k-1$ vertices by
  their indices in the neighbor list of $v$ in $H$. If $x=v$, we first
  choose a new $v\in S\setminus\{x\}$ and recompute the indices by
  rescanning the input.
  Every valid destination then lies in $N_H(v)$, so we need only guess
  the index of $y$. After checking the move, we replace the index of $x$
  by that of $y$. This uses $O(k\log\Delta(H)+\log N)$ bits and
  takes polynomial time since the move bound is unary.
\end{proof}

\clearpage
\begingroup
\small
\setlength{\tabcolsep}{.006\linewidth}
\renewcommand{\arraystretch}{1.13}
\setlength{\arrayrulewidth}{.25pt}
\newcolumntype{L}[1]{>{\raggedright\arraybackslash}p{#1}}

\begin{longtable}{@{} L{.340\linewidth} L{.158\linewidth} L{.131\linewidth}
                      L{.148\linewidth} L{.175\linewidth} @{}}
\caption{Parameters, running-time bases and source problems for
  \cref{thm:applications}. References to~\cite{BodlaenderCW22,wg/BodlaenderHL25}
  use the full versions.}
\label{tab:applications}\\
\hline
\textbf{Problem} & \textbf{Parameter $k$} & \textbf{Base $n$} & \textbf{Reference} & \textbf{Source Problem} \\ \hline
\endfirsthead

\multicolumn{5}{@{}l}{\textbf{Table~\thetable} (continued)}\\[2pt]
\hline
\textbf{Problem} & \textbf{Parameter $k$} & \textbf{Base $n$} & \textbf{Reference} & \textbf{Source Problem} \\ \hline
\endhead

\hline
\endfoot
\endlastfoot

\textsc{Chained Multicolored Independent Set}
  & \# colors per layer
  & color class size in a layer
  & \cite[Cor.~12]{BodlaenderGNS24}
  & \cmclique \\ \hline

\textsc{Binary CSP}
  & pathwidth, pathwidth plus maximum degree, or bandwidth
  & domain size
  & \cite[Thm.~13]{BodlaenderGNS24}
  & \cmclique \\ \hline

\textsc{Binary CSP} on a grid
  & grid height
  & domain size
  & \cite[Thm.~1]{dam/BodlaenderS26}
  & \textsc{Binary CSP} \\ \hline

\textsc{Scattered Set}
  & pathwidth
  & required distance $d$
  & \cite[Thms.~1, 3]{dam/BodlaenderS26}
  & \textsc{Binary CSP} on a grid \\ \hline

\textsc{List Coloring}
  & pathwidth
  & list size
  & \cite[Thm.~15]{BodlaenderGNS24}
  & \textsc{Binary CSP} \\ \hline

\textsc{Precoloring Extension}
  & pathwidth
  & \# available colors
  & \cite[Cor.~16]{BodlaenderGNS24}
  & \textsc{List Coloring} \\ \hline

$P_{\mathrm{\# jobs}} \mid \mathrm{conc} \mid C_{\max}$
  & pathwidth of conflict graph
  & makespan
  & \cite[Thm.~1, Sec.~4.1]{wg/BodlaenderHL25}
  & \textsc{Precoloring Extension} \\ \hline

$P_{\mathrm{\# jobs}} \mid \mathrm{conc}, p_j = 1, r_j \ge 0 \mid \gamma$\newline
$\gamma \in \{L_{\max}, W C_{\max}\}$
  & pathwidth of conflict graph
  & makespan
  & \cite[Thms.~1,7]{wg/BodlaenderHL25}
  & \textsc{Precoloring Extension} \\ \hline

\textsc{All-or-Nothing Flow} (even if every capacity is one or two)
  & pathwidth
  & maximum weighted degree
  & Lem.~\ref{lem:all-or-nothing}
  & \textsc{Binary CSP} \\ \hline

\textsc{Target}, \textsc{Minimum}, or \textsc{Maximum Outdegree Orientation}
  with per-vertex targets (even if every weight is one or two).
  The maximum variant is also called \textsc{Chosen Maximum Outdegree}.
  & pathwidth
  & maximum weighted degree
  & \cite[Cor.~6.3]{BodlaenderCW22},
    Lem.~\ref{lem:all-or-nothing},~\cite[Cor.~4(2)]{dam/BodlaenderS26}
  & \textsc{All-or-Nothing Flow} \\ \hline

\textsc{Outdegree Restricted Orientation}
  & pathwidth
  & maximum weighted degree
  & \cite[Cor.~6.3]{BodlaenderCW22}
  & \textsc{Target Outdegree Orientation} \\ \hline

\textsc{Circulating Orientation}
  & pathwidth
  & maximum weighted degree
  & Thm.~\ref{thm:applications}, \cite[Cor.~6.3]{BodlaenderCW22}
  & \textsc{Target Outdegree Orientation} \\ \hline

\textsc{Minimum Maximum Outdegree}
  & pathwidth
  & maximum weighted degree
  & \cite[Lem.~3.3, Cor.~6.3]{BodlaenderCW22}
  & \textsc{Chosen Maximum Outdegree} \\ \hline

\textsc{Undirected Flow with Lower Bounds}
  & pathwidth
  & maximum weighted degree
  & \cite[Cor.~6.3]{BodlaenderCW22}
  & \textsc{Circulating Orientation} \\ \hline

\textsc{Max Cut}
  & linear clique-width
  & maximum degree
  & \cite[Thm.~2]{BodlaenderGJJL25}
  & \textsc{Circulating Orientation} \\ \hline

\textsc{Capacitated (Red--Blue) Dominating Set}
  & pathwidth
  & maximum vertex capacity / degree
  & \cite[Thm.~5]{BodlaenderGJJL25}, \cite[Sec.~6.4]{dam/BodlaenderS26}
  & \textsc{Maximum Outdegree Orientation} \\ \hline

\textsc{Capacitated Vertex Cover}
  & pathwidth
  & maximum vertex capacity / degree
  & \cite[Thm.~11]{BodlaenderGJJL25}, \cite[Sec.~6.5]{dam/BodlaenderS26}
  & \textsc{Maximum Outdegree Orientation} \\ \hline

$f$-\textsc{Dominating Set} (including $d$-\textsc{Dominating Set}
  with a common demand $d$ given in the input)
  & pathwidth
  & maximum demand / degree
  & \cite[Sec.~6.6]{dam/BodlaenderS26}
  & \textsc{Minimum Outdegree Orientation} \\ \hline

\textsc{Target Set Selection}
  & pathwidth
  & maximum threshold / degree
  & \cite[Sec.~6.7]{dam/BodlaenderS26}
  & \textsc{Minimum Outdegree Orientation} \\ \hline

\textsc{Timed Clique Reconfiguration} (sliding or jumping, unary move bound)
  & \# tokens
  & maximum degree
  & \cite[Thm.~30, Cors.~33, 34]{BodlaenderGS26}
  & \cmclique \\ \hline

\textsc{Timed Independent Set Reconfiguration} (sliding or jumping, unary move bound)
  & \# tokens
  & maximum degree of complement
  & \cite[Thm.~30, Cors.~33, 34]{BodlaenderGS26}
  & \textsc{Timed Clique Reconfiguration} \\ \hline

\textsc{Generalized Unary Bin Packing}
  & pathwidth
  & sum target $B$
  & \cite[Thm.~3.3]{RUBP}
  & \textsc{Target Outdegree Orientation} \\ \hline

\textsc{Equitable Connected Partition}
  & pathwidth
  & component size $q$
  & \cite[Thm.~4.1]{RUBP}
  & \textsc{Generalized Unary Bin Packing} \\ \hline

\end{longtable}
\endgroup

%% file: pweth.bib
@inproceedings{Lampis25,
  author       = {Michael Lampis},
  title        = {The Primal Pathwidth {SETH}},
  note         = {Full version: \href{https://arxiv.org/abs/2403.07239v2}{arXiv:2403.07239v2}},
  booktitle    = {Proceedings of the 2025 Annual {ACM-SIAM} Symposium on Discrete Algorithms,
                  {SODA} 2025},
  pages        = {1494--1564},
  publisher    = {{SIAM}},
  year         = {2025},
  doi          = {10.1137/1.9781611978322.47}
}

@inproceedings{IwataY15,
  author       = {Yoichi Iwata and
                  Yuichi Yoshida},
  title        = {On the Equivalence among Problems of Bounded Width},
  booktitle    = {Algorithms - {ESA} 2015 - 23rd Annual European Symposium},
  series       = {Lecture Notes in Computer Science},
  volume       = {9294},
  pages        = {754--765},
  publisher    = {Springer},
  year         = {2015},
  doi          = {10.1007/978-3-662-48350-3_63}
}

@inproceedings{Lampis26a,
  author       = {Michael Lampis},
  title        = {Circuits and Backdoors: Five Shades of the {SETH}},
  booktitle    = {{SODA}},
  pages        = {1945--2001},
  publisher    = {{SIAM}},
  year         = {2026}
}

@article{Barrington89,
  author       = {David A. Mix Barrington},
  title        = {Bounded-Width Polynomial-Size Branching Programs Recognize Exactly
                  Those Languages in {NC}{\({^1}\)}},
  journal      = {J. Comput. Syst. Sci.},
  volume       = {38},
  number       = {1},
  pages        = {150--164},
  year         = {1989},
  doi          = {10.1016/0022-0000(89)90037-8}
}

@article{BodlaenderGNS24,
  author       = {Hans L. Bodlaender and
                  Carla Groenland and
                  Jesper Nederlof and
                  C{\'{e}}line M. F. Swennenhuis},
  title        = {Parameterized problems complete for nondeterministic {FPT} time and
                  logarithmic space},
  journal      = {Inf. Comput.},
  volume       = {300},
  pages        = {105195},
  year         = {2024}
}

@article{BodlaenderGJJL25,
  author       = {Hans L. Bodlaender and
                  Carla Groenland and
                  Hugo Jacob and
                  Lars Jaffke and
                  Paloma T. Lima},
  title        = {{XNLP}-Completeness for Parameterized Problems on Graphs with a Linear
                  Structure},
  journal      = {Algorithmica},
  volume       = {87},
  number       = {4},
  pages        = {465--506},
  year         = {2025}
}

@inproceedings{CaiJ01,
  author       = {Liming Cai and
                  David W. Juedes},
  title        = {Subexponential Parameterized Algorithms Collapse the {W}-Hierarchy},
  booktitle    = {{ICALP}},
  series       = {Lecture Notes in Computer Science},
  volume       = {2076},
  pages        = {273--284},
  publisher    = {Springer},
  year         = {2001}
}

@article{ChenCFHJKX05,
  author       = {Jianer Chen and
                  Benny Chor and
                  Mike Fellows and
                  Xiuzhen Huang and
                  David W. Juedes and
                  Iyad A. Kanj and
                  Ge Xia},
  title        = {Tight lower bounds for certain parameterized {NP}-hard problems},
  journal      = {Inf. Comput.},
  volume       = {201},
  number       = {2},
  pages        = {216--231},
  year         = {2005}
}

@article{ElberfeldST15,
  author       = {Michael Elberfeld and
                  Christoph Stockhusen and
                  Till Tantau},
  title        = {On the Space and Circuit Complexity of Parameterized Problems: Classes
                  and Completeness},
  journal      = {Algorithmica},
  volume       = {71},
  number       = {3},
  pages        = {661--701},
  year         = {2015}
}

@article{LokshtanovMS18b,
  author       = {Daniel Lokshtanov and
                  D{\'{a}}niel Marx and
                  Saket Saurabh},
  title        = {Slightly Superexponential Parameterized Problems},
  journal      = {{SIAM} J. Comput.},
  volume       = {47},
  number       = {3},
  pages        = {675--702},
  year         = {2018},
  doi          = {10.1137/16M1104834}
}

@book{CyganFKLMPPS15,
  author       = {Marek Cygan and
                  Fedor V. Fomin and
                  Lukasz Kowalik and
                  Daniel Lokshtanov and
                  D{\'{a}}niel Marx and
                  Marcin Pilipczuk and
                  Michal Pilipczuk and
                  Saket Saurabh},
  title        = {Parameterized Algorithms},
  publisher    = {Springer},
  year         = {2015},
  doi          = {10.1007/978-3-319-21275-3},
  isbn         = {978-3-319-21274-6}
}

@misc{mithardnessgroup2026,
      title={{ETH} is Dead, Long Live {SH}},
      author={MIT Hardness Group and Josh Brunner and Erik D. Demaine and Fabian Frei and Timothy Gomez and Markus Hecher and Jeffery Li and Jayson Lynch},
      year={2026},
      eprint={2611.02650},
      archivePrefix={arXiv},
      primaryClass={cs.CC},
      url={https://arxiv.org/abs/2611.02650},
}

@misc{RUBP,
      title={Hardness proofs for XNLP and XALP using Generalized Unary Bin Packing},
      author={Hans L. Bodlaender and Tesshu Hanaka and Yota Otachi},
      year={2026},
      eprint={2612.16622},
      archivePrefix={arXiv},
      primaryClass={cs.CC},
      url={https://arxiv.org/abs/2612.16622},
}

@manual{szeider2026,
  title        = {After {ETH}: the $k \times k$ Clique Hypothesis},
  author       = {Szeider, Stefan},
  month        = oct,
  year         = 2026,
  doi          = {10.5281/zenodo.23797197},
  url          = {https://doi.org/10.5281/zenodo.23797197}, }

@article{ImpagliazzoP01,
  author       = {Russell Impagliazzo and
                  Ramamohan Paturi},
  title        = {On the Complexity of k-SAT},
  journal      = {J. Comput. Syst. Sci.},
  volume       = {62},
  number       = {2},
  pages        = {367--375},
  year         = {2001},
  doi          = {10.1006/JCSS.2000.1727}
}

@inproceedings{Lampis26b,
  author       = {Michael Lampis},
  title        = {$k$-{SUM} Hardness Implies Treewidth-{SETH}},
  booktitle    = {{SODA}},
  pages        = {1916--1944},
  publisher    = {{SIAM}},
  year         = {2026}
}

@article{BodlaenderGS26,
  author       = {Hans L. Bodlaender and
                  Carla Groenland and
                  C{\'{e}}line M. F. Swennenhuis},
  title        = {Parameterized Complexities of Dominating and Independent Set Reconfiguration},
  journal      = {Algorithmica},
  volume       = {88},
  number       = {3},
  pages        = {39},
  year         = {2026}
}

@inproceedings{BodlaenderCW22,
  author       = {Hans L. Bodlaender and
                  Gunther Cornelissen and
                  Marieke van der Wegen},
  title        = {Problems Hard for Treewidth but Easy for Stable Gonality},
  note         = {Full version: \href{https://arxiv.org/abs/2202.06838}{arXiv:2202.06838}},
  booktitle    = {{WG}},
  series       = {Lecture Notes in Computer Science},
  volume       = {13453},
  pages        = {84--97},
  publisher    = {Springer},
  year         = {2022}
}

@inproceedings{iwoca/BodlaenderM26,
  author       = {Hans L. Bodlaender and
                  Maher Mallem},
  title        = {The Parameterized Complexity of Scheduling with Precedence Delays:
                  Shuffle Product and Directed Bandwidth},
  booktitle    = {Combinatorial Algorithms - 37th International Workshop, {IWOCA} 2026, Proceedings},
  series       = {Lecture Notes in Computer Science},
  volume       = {16587},
  pages        = {146--160},
  publisher    = {Springer},
  year         = {2026},
  doi          = {10.1007/978-3-032-27732-9_11}
}

@inproceedings{iwpec/BodlaenderMOPL23,
  author       = {Hans L. Bodlaender and
                  Isja Mannens and
                  Jelle J. Oostveen and
                  Sukanya Pandey and
                  Erik Jan van Leeuwen},
  title        = {The Parameterised Complexity Of Integer Multicommodity Flow},
  booktitle    = {18th International Symposium on Parameterized and Exact Computation,
                  {IPEC} 2023},
  series       = {LIPIcs},
  volume       = {285},
  pages        = {6:1--6:19},
  publisher    = {Schloss Dagstuhl - Leibniz-Zentrum f{\"{u}}r Informatik},
  year         = {2023},
  doi          = {10.4230/LIPICS.IPEC.2023.6}
}

@article{FominGLSZ19,
  author       = {Fedor V. Fomin and
                  Petr A. Golovach and
                  Daniel Lokshtanov and
                  Saket Saurabh and
                  Meirav Zehavi},
  title        = {Clique-width {III:} Hamiltonian Cycle and the Odd Case of Graph Coloring},
  journal      = {{ACM} Trans. Algorithms},
  volume       = {15},
  number       = {1},
  pages        = {9:1--9:27},
  year         = {2019}
}

@inproceedings{BodlaenderGJPP22,
  author       = {Hans L. Bodlaender and
                  Carla Groenland and
                  Hugo Jacob and
                  Marcin Pilipczuk and
                  Michal Pilipczuk},
  title        = {On the Complexity of Problems on Tree-Structured Graphs},
  booktitle    = {{IPEC}},
  series       = {LIPIcs},
  volume       = {249},
  pages        = {6:1--6:17},
  publisher    = {Schloss Dagstuhl - Leibniz-Zentrum f{\"{u}}r Informatik},
  year         = {2022}
}

@article{StearnsH90,
  author       = {Richard Edwin Stearns and
                  Harry B. Hunt III},
  title        = {Power Indices and Easier Hard Problems},
  journal      = {Math. Syst. Theory},
  volume       = {23},
  number       = {4},
  pages        = {209--225},
  year         = {1990}
}

@misc{molter2026,
      title={Running-Time Lower Bounds under {FPT} $\neq$ {W[1]}},
      author={Hendrik Molter},
      year={2026},
      eprint={2611.26080},
      archivePrefix={arXiv},
      primaryClass={cs.DS},
      url={https://arxiv.org/abs/2611.26080},
}

@inproceedings{BergougnouxKN23,
  author       = {Benjamin Bergougnoux and
                  Tuukka Korhonen and
                  Jesper Nederlof},
  title        = {Tight Lower Bounds for Problems Parameterized by Rank-Width},
  booktitle    = {{STACS}},
  series       = {LIPIcs},
  volume       = {254},
  pages        = {11:1--11:17},
  publisher    = {Schloss Dagstuhl - Leibniz-Zentrum f{\"{u}}r Informatik},
  year         = {2023}
}

@article{Guillemot11,
  author       = {Sylvain Guillemot},
  title        = {Parameterized complexity and approximability of the Longest Compatible
                  Sequence problem},
  journal      = {Discret. Optim.},
  volume       = {8},
  number       = {1},
  pages        = {50--60},
  year         = {2011},
  doi          = {10.1016/J.DISOPT.2010.08.003}
}

@inproceedings{wg/LampisV25,
  author       = {Michael Lampis and
                  Manolis Vasilakis},
  title        = {Structural Parameterizations for Induced and Acyclic Matching},
  note         = {Full version: \href{https://arxiv.org/abs/2502.14161v2}{arXiv:2502.14161v2}},
  booktitle    = {Graph-Theoretic Concepts in Computer Science - 51st International
                  Workshop, {WG} 2025},
  series       = {Lecture Notes in Computer Science},
  volume       = {16124},
  pages        = {360--376},
  publisher    = {Springer},
  year         = {2025},
  doi          = {10.1007/978-3-032-11835-6_26}
}

@inproceedings{esa/LampisL26,
  author       = {Michael Lampis and
                  Yiren Lu},
  title        = {Pure {Nash} Equilibria in Graphical Games of Bounded Width Revisited},
  booktitle    = {34th Annual European Symposium on Algorithms, {ESA} 2026},
  series       = {LIPIcs},
  volume       = {388},
  pages        = {74:1--74:23},
  publisher    = {Schloss Dagstuhl - Leibniz-Zentrum f{\"{u}}r Informatik},
  year         = {2026},
  doi          = {10.4230/LIPICS.ESA.2026.74}
}

@article{dam/BodlaenderS26,
  author       = {Hans L. Bodlaender and
                  Krisztina Szil{\'{a}}gyi},
  title        = {{XALP}-completeness of parameterized problems on planar graphs},
  journal      = {Discret. Appl. Math.},
  volume       = {386},
  pages        = {156--174},
  year         = {2026},
  doi          = {10.1016/J.DAM.2026.01.021}
}

@misc{arxiv/LampisV26,
  author       = {Michael Lampis and
                  Manolis Vasilakis},
  title        = {Parameterized Capacitated Vertex Cover Revisited},
  year         = {2026},
  eprint       = {2604.18746},
  url          = {https://arxiv.org/abs/2604.18746v2},
  primaryclass = {cs.DS}
}

@inproceedings{wg/BodlaenderHL25,
  author       = {Hans L. Bodlaender and Danny Hermelin and Erik Jan van Leeuwen},
  title        = {Concurrency Constrained Scheduling with Tree-Like Constraints},
  booktitle    = {Graph-Theoretic Concepts in Computer Science ({WG} 2025)},
  series       = {Lecture Notes in Computer Science},
  volume       = {16124},
  pages        = {105--120},
  publisher    = {Springer},
  year         = {2026},
  doi          = {10.1007/978-3-032-11835-6_8},
  url          = {https://arxiv.org/abs/2504.21502v2}
}

@misc{hexagon:2610.00577v1,
  title={A $2^{o(n)}$ Time Algorithm for 3-{SAT}},
  key={hexagon:2610.00577v1},
  howpublished={Hexagon preprint hexagon:2610.00577v1},
  year={2026},
  note={Contributors: Anthropic},
  url={https://hexagonmath.org/2610.00577v1}
}

@misc{OpenAI26,
  author = {{OpenAI}},
  title = {The {Exponential Time Hypothesis} is False},
  year = {2026},
  month = oct,
  note = {Dated October 17, revised October 25, 2026.
    \url{https://github.com/openai/math/tree/main/preprints/The-Exponential-Time-Hypothesis-is-False-October-25-2026}.
    Publicly announced October 26, 2026:
    \url{https://openai.com/index/building-scientific-understanding-with-academic-communities/}}
}

@misc{koana2026,
      title={On Problems Exactly as Hard as FPT = W[1]}, 
      author={Tomohiro Koana and Soh Kumabe},
      year={2026},
      eprint={2612.10657},
      archivePrefix={arXiv},
      primaryClass={cs.CC},
      url={https://arxiv.org/abs/2612.10657}, 
}

@misc{kundu2026,
      title={After ETH: Foundations of Subexponential Parameterized Algorithms}, 
      author={Madhumita Kundu and Fahad Panolan and Saket Saurabh and Jie Xue and Meirav Zehavi},
      year={2026},
      eprint={2612.03668},
      archivePrefix={arXiv},
      primaryClass={cs.DS},
      url={https://arxiv.org/abs/2612.03668}, 
}

@article{FlumG04,
  author       = {J{\"{o}}rg Flum and
                  Martin Grohe},
  title        = {Parametrized Complexity and Subexponential Time (Column: Computational
                  Complexity)},
  journal      = {Bull. {EATCS}},
  volume       = {84},
  pages        = {71--100},
  year         = {2004}
}

@article{BonetB94,
  author       = {Maria Luisa Bonet and
                  Samuel R. Buss},
  title        = {Size-Depth Tradeoffs for Boolean Fomulae},
  journal      = {Inf. Process. Lett.},
  volume       = {49},
  number       = {3},
  pages        = {151--155},
  year         = {1994}
}

@inproceedings{Bringmann17,
  author       = {Karl Bringmann},
  title        = {A Near-Linear Pseudopolynomial Time Algorithm for Subset Sum},
  booktitle    = {{SODA}},
  pages        = {1073--1084},
  publisher    = {{SIAM}},
  year         = {2017}
}

@article{ChenFlum09,
  author  = {Yijia Chen and J{\"o}rg Flum},
  title   = {Subexponential Time and Fixed-Parameter Tractability:
             Exploiting the Miniaturization Mapping},
  journal = {Journal of Logic and Computation},
  volume  = {19},
  number  = {1},
  pages   = {89--122},
  year    = {2009},
  doi     = {10.1093/logcom/exn029}
}

@article{PilipczukW18,
  author       = {Michal Pilipczuk and
                  Marcin Wrochna},
  title        = {On Space Efficiency of Algorithms Working on Structural Decompositions
                  of Graphs},
  journal      = {{ACM} Trans. Comput. Theory},
  volume       = {9},
  number       = {4},
  pages        = {18:1--18:36},
  year         = {2018}
}

@article{AllenderCLPT14,
  author       = {Eric Allender and
                  Shiteng Chen and
                  Tiancheng Lou and
                  Periklis A. Papakonstantinou and
                  Bangsheng Tang},
  title        = {Width-Parametrized {SAT:} Time--Space Tradeoffs},
  journal      = {Theory Comput.},
  volume       = {10},
  pages        = {297--339},
  year         = {2014}
}
